\documentclass[10pt,letterpaper]{article}
\usepackage{iftex}
\newif\ifhtmlmode\htmlmodefalse
\ifXeTeX\else\ifLuaTeX\else\htmlmodetrue\fi\fi
\makeatletter
\@ifundefined{iflatexml}{%
  \IfFileExists{latexml.sty}{\usepackage{latexml}}{}%
}{}
\@ifundefined{iflatexml}{\newif\iflatexml\latexmlfalse}{}
\makeatother
\iflatexml\htmlmodetrue\fi
\newif\ifanon\anonfalse

\ifhtmlmode
\usepackage{amsmath,amssymb,amsthm,booktabs,graphicx,xcolor,caption}
\else
\usepackage[top=0.80in,bottom=0.76in,left=0.74in,right=0.74in,headsep=14pt,headheight=14pt,footskip=26pt]{geometry}
\usepackage{amsmath,amsthm}
\usepackage{fontspec}
\usepackage{unicode-math}
\usepackage{booktabs,graphicx,xcolor,multicol,fancyhdr,caption}
\fi
\usepackage[numbers,sort&compress]{natbib}
\usepackage[unicode]{hyperref}
\definecolor{ink}{HTML}{172235}
\definecolor{blue}{HTML}{1D59CA}
\definecolor{orange}{HTML}{B94A15}
\definecolor{teal}{HTML}{127369}
\definecolor{plum}{HTML}{5B3EA6}
\definecolor{slate}{HTML}{485974}
\definecolor{paper}{HTML}{F3F7FD}
\hypersetup{colorlinks=true,allcolors=blue,pdftitle={CATCH — Conservative Analytic Tile Coverage Hierarchy for Nonlinear 3D Gaussian Splatting},pdfauthor={Cosmin Bararu}}
\newcommand{\room}[1]{\par\penalty-100\begingroup\dimen0=#1\relax\dimen2=\pagegoal\advance\dimen2-\pagetotal
  \ifdim\dimen0>\dimen2 \ifdim\dimen2>0pt \vfil\fi\break\fi\endgroup}
\newcommand{\art}[2]{\includegraphics[width=#1\linewidth]{figures/#2.pdf}}
\newcommand{\norm}[1]{\lVert#1\rVert}
\newcommand{\best}[1]{{\color{blue}\bfseries #1}}

\newcommand{\tabwide}[2]{\begin{tabular*}{\linewidth}{@{\extracolsep{\fill}}#1@{}}\toprule #2\bottomrule\end{tabular*}}

\newcommand{\herocap}{Truck under an Equidistant $180^\circ$ fisheye lens (exact-ray audit on 245,813 deterministic splats at $384\times 384$). Left: brute-force exact 3D-ray reference. Center: 3DGUT-style 7-point UT ($20\times$ amplified $|\mathrm{RGB}-\mathrm{Oracle}|$) drops 2,443 splat--tile pairs across 408 of 576 tiles ($37.42$\,dB, max error $0.448$). Right: CATCH produces zero RGB difference across every pixel (solid black $20\times$ error map, 0 missed tiles, $\mathrm{PSNR}=\infty$) while routing $83.7\%$ of visible splats through its one-load fast path at $+17.1\%$ submitted tile pairs.}
\newcommand{\herogrid}{%
\begin{tabular*}{\linewidth}{@{\extracolsep{\fill}}ccc@{}}
{\sffamily\footnotesize\bfseries Exact-ray reference · $180^\circ$ Equidistant} &
{\sffamily\footnotesize\bfseries\color{orange} 3DGUT-style 7-pt UT · $20\times$ error} &
{\sffamily\footnotesize\bfseries\color{blue} CATCH · Zero RGB diff ($20\times$)}\\[2pt]
\includegraphics[width=.258\linewidth]{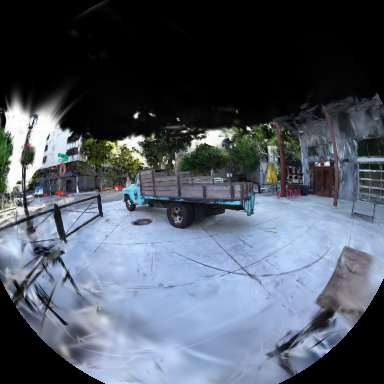} &
\includegraphics[width=.258\linewidth]{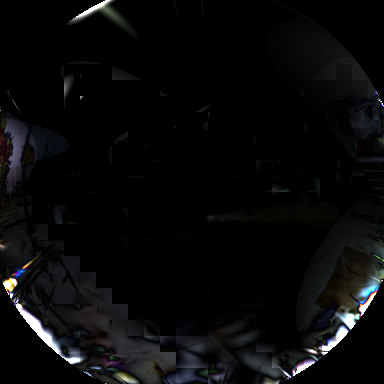} &
\fboxsep=0pt\fboxrule=0.6pt{\color{blue!45}\fbox{\includegraphics[width=.256\linewidth]{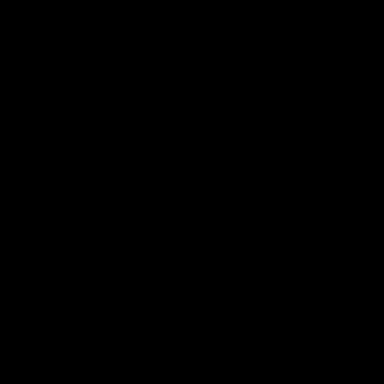}}}\\[2pt]
{\sffamily\scriptsize\color{slate}245,813 splats · $384\times 384$ exact ray} &
{\sffamily\scriptsize\color{orange}\textbf{2,443 missed pairs} · 37.42\,dB · 393k pairs} &
{\sffamily\scriptsize\color{blue}\textbf{Zero RGB diff · 0 missed · $\mathbf{\infty}$\,dB} · 460k pairs}
\end{tabular*}}

\ifhtmlmode
\definecolor{slate}{HTML}{64748B}
\newenvironment{cols}{}{}

\newcommand{\secname}[1]{\section{#1}}
\newcommand{\Spread}[2]{\section{#2}}
\newcommand{\minihead}[1]{\subsection*{#1}}
\newcommand{\WideHere}[3]{\begin{figure}[htbp]\centering #2\caption{#3}\label{#1}\end{figure}}
\newcommand{\Wide}[3]{\begin{figure}[htbp]\centering #2\caption{#3}\label{#1}\end{figure}}
\newcommand{\Data}[3]{\begin{table}[htbp]\centering #2\caption{#3}\label{#1}\end{table}}
\newcommand{\Panel}[2]{\begin{quote}\noindent\textbf{#1.}\par\smallskip #2\end{quote}}
\newcommand{\pill}[3]{\item \textbf{#1\enspace #2:} #3}
\renewcommand{\room}[1]{}
\renewcommand{\best}[1]{\textbf{#1}}

\title{CATCH: Conservative Analytic Tile Coverage Hierarchy for Nonlinear 3D Gaussian Splatting}
\author{Cosmin Bararu}
\date{December 2026}
\else
\newenvironment{cols}{\begin{multicols}{2}\raggedcolumns\noindent\ignorespaces}{\end{multicols}}
\newcommand{\secname}[1]{{\par\noindent\sffamily\bfseries\fontsize{17}{20}\selectfont\color{ink}{\color{blue}\thesection}\enspace #1\par}}
\newcommand{\Spread}[2]{\room{.22\textheight}\addvspace{20pt}\markboth{#1}{}\refstepcounter{section}\pdfbookmark[1]{#2}{sp\thesection}\secname{#2}\vspace{8pt}}
\newcommand{\minihead}[1]{\par\addvspace{9pt}{\noindent\sffamily\bfseries\color{ink}#1\par}\nobreak\noindent\ignorespaces}
\newcommand{\WideHere}[3]{\par\addvspace{6pt}\noindent\begin{minipage}{\linewidth}\centering #2\par\captionof{figure}{#3}\label{#1}\end{minipage}\par\addvspace{8pt}}
\newcommand{\Wide}[3]{\begin{figure}[!htbp]\centering #2\par\caption{#3}\label{#1}\end{figure}}
\newcommand{\Data}[3]{\begin{table}[!htbp]\centering\small\sffamily\renewcommand{\arraystretch}{1.22}#2\par\caption{#3}\label{#1}\end{table}}
\newcommand{\Panel}[2]{\par\addvspace{7pt}\noindent\begingroup\setlength\fboxsep{0pt}\colorbox{paper}{\color{blue}\vrule width 2.1pt\hspace{11pt}\begin{minipage}{\dimexpr\linewidth-24.1pt}\color{ink}\vspace{8pt}{\sffamily\bfseries\small\color{blue}#1\par}\vspace{3pt}\noindent #2\par\vspace{8pt}\end{minipage}\hspace{11pt}}\endgroup\par\addvspace{10pt}}
\newcommand{\pill}[3]{\begin{minipage}[t]{.313\linewidth}\sffamily\small{\bfseries\color{blue}#1\enspace #2}\par\vspace{1pt}{\color{slate}#3}\end{minipage}}
\fi

\begin{document}
\ifhtmlmode
\maketitle
\begin{abstract}
CATCH (Conservative Analytic Tile Coverage Hierarchy) is a training-free method for deciding which image tiles a 3D Gaussian can reach through nonlinear and rolling-shutter cameras. It replaces 3DGUT's 7-point Unscented Transform (UT) so wide-angle fisheye, telephoto, and moving sensors used in autonomous vehicles, drones, and robotics do not lose visible geometry.

A 7-point UT can miss the edges of large, peripheral, or moving Gaussians while running extra nonlinear projections on typical splats. Once a tile is discarded early, exact 3D-ray shading cannot recover what was dropped. CATCH reuses the camera derivative already computed for antialiasing on small splats, bounds difficult projections geometrically, and prunes empty tiles using the rays the camera actually samples.

Across twelve static 4K SciArt views, CATCH matches its own unpruned reference pixel for pixel in both a research and a production renderer. In the research renderer, it sorts fewer splat--tile pairs than UT (93.67M vs. 94.18M), whose image differs at 25.7M pixels. Under 4K rolling shutter, CATCH matches the swept reference across all 99.53M pixels, while UT omits 2,139,459 splat--tile pairs with a valid hit.

These misses come from sampling seven points, not from a slow implementation: speeding UT up left its static images unchanged. CATCH can be both more correct and faster than a highly optimized UT: in the research renderer, against the fastest UT variant we built, it had lower median and p95 frame times in all eight static 4K tests on L40S and A10G GPUs, with 3--12\% faster culling and tile emission. On RTX 5070 Ti and under rolling shutter, its full coverage added at most 9.2\% to median frame time. We machine-check 89 algebraic and discrete statements in Lean 4 and test the continuous and floating-point steps separately.

\end{abstract}
\begin{itemize}
\pill{01}{Skip}{Bypass six nonlinear projections on up to 98.5\% of splats (4.1$\times$ fewer under rolling shutter).}
\pill{02}{Tighten}{Keep the tiles UT misses, and beat an equally optimized UT in all eight static L40S and A10G 4K tests.}
\pill{03}{Verify}{Machine-check 89 theorems across 19 Lean 4 modules + zero cutouts on 99.5M RS pixels.}
\end{itemize}
\WideHere{hero}{\herogrid}{\herocap}
\section{Introduction}
\else
\color{ink}
\thispagestyle{empty}
\noindent{\color{blue}\rule{.24\linewidth}{2.3pt}}{\color{blue!18}\rule{.76\linewidth}{.5pt}}\par\vspace{5pt}
\noindent{\sffamily\footnotesize\color{slate}{\bfseries\color{blue} RESEARCH PREPRINT}\quad / \quad 3D GAUSSIAN SPLATTING\hfill DECEMBER 2026}\par\vspace{4pt}
\noindent{\sffamily\bfseries\fontsize{20}{23.2}\selectfont CATCH: Conservative Analytic Tile Coverage Hierarchy\\for Nonlinear 3D Gaussian Splatting\par}\vspace{5pt}
\noindent{\sffamily\bfseries Cosmin Bararu}\par\vspace{6pt}
\noindent\pill{01}{Skip}{Bypass six nonlinear projections on up to 98.5\% of splats (4.1$\times$ fewer under rolling shutter).}\hfill
\pill{02}{Tighten}{Keep the tiles UT misses, and beat an equally optimized UT in all eight static L40S and A10G 4K tests.}\hfill
\pill{03}{Verify}{Machine-check 89 theorems across 19 Lean 4 modules + zero cutouts on 99.5M RS pixels.}
\par\vspace{4pt}{\color{blue!20}\hrule}\vspace{3pt}
\WideHere{hero}{\herogrid}{\herocap}
\Panel{ABSTRACT}{\setlength{\parindent}{0pt}\setlength{\parskip}{3.2pt}\small CATCH (Conservative Analytic Tile Coverage Hierarchy) is a training-free method for deciding which image tiles a 3D Gaussian can reach through nonlinear and rolling-shutter cameras. It replaces 3DGUT's 7-point Unscented Transform (UT) so wide-angle fisheye, telephoto, and moving sensors used in autonomous vehicles, drones, and robotics do not lose visible geometry.

A 7-point UT can miss the edges of large, peripheral, or moving Gaussians while running extra nonlinear projections on typical splats. Once a tile is discarded early, exact 3D-ray shading cannot recover what was dropped. CATCH reuses the camera derivative already computed for antialiasing on small splats, bounds difficult projections geometrically, and prunes empty tiles using the rays the camera actually samples.

Across twelve static 4K SciArt views, CATCH matches its own unpruned reference pixel for pixel in both a research and a production renderer. In the research renderer, it sorts fewer splat--tile pairs than UT (93.67M vs. 94.18M), whose image differs at 25.7M pixels. Under 4K rolling shutter, CATCH matches the swept reference across all 99.53M pixels, while UT omits 2,139,459 splat--tile pairs with a valid hit.

These misses come from sampling seven points, not from a slow implementation: speeding UT up left its static images unchanged. CATCH can be both more correct and faster than a highly optimized UT: in the research renderer, against the fastest UT variant we built, it had lower median and p95 frame times in all eight static 4K tests on L40S and A10G GPUs, with 3--12\% faster culling and tile emission. On RTX 5070 Ti and under rolling shutter, its full coverage added at most 9.2\% to median frame time. We machine-check 89 algebraic and discrete statements in Lean 4 and test the continuous and floating-point steps separately.
}
\clearpage
\refstepcounter{section}\pdfbookmark[1]{Introduction}{opening}
\noindent{\sffamily\bfseries\large{\color{blue}1}\enspace Introduction}\par\vspace{4pt}
\fi
\begin{cols}
Exact-ray 3D Gaussian Splatting pipelines~\cite{moenneloccoz20243dgrt,wu20253dgut} evaluate every Gaussian's exact 3D Mahalanobis response along each pixel's unprojected camera ray, solving nonlinear lens shading cleanly for wide fisheye, polynomial, and rolling-shutter cameras. That decoupling changes what the 2D cull pass is actually for: \emph{as long as the 2D footprint covers every pixel ray where $\alpha \ge 1/255$, the footprint never alters a single pixel color.}

Running an inline 7-sigma-point Unscented Transform (UT)~\cite{wan2000ukf}—as popularized by NVIDIA's 3DGUT~\cite{wu20253dgut}—on every splat fails that contract at both ends. On up to 98.5\% of splats (95\% average), anti-aliasing~\cite{yu2024mipsplatting} already evaluates the camera Jacobian $J(\mathbf{p}_0)$ and the $2\times 3$ product $B = J(\mathbf{p}_0)A_{\mathrm{filt}}$, yet inline UT discards $B$, executes extra nonlinear projections ($4.1\times$ more even under warm-started rolling-shutter UT), and inflates warp register pressure. On the remaining large, peripheral, or moving splats, sampling only six axis points at $\sqrt{3}\sigma$ misses off-axis diagonals of the $3.33\sigma$ support ellipsoid, collapses sigma pairs near $\theta_{\max}$, and drops border-straddling splats—producing sharp $16\times 16$ tile cutouts ($22.3$--$43.8$\,dB against exact-ray references, Fig.~\ref{hero}).

For physical AI—autonomous vehicles, delivery drones, and embodied robots—those geometric blind spots are a direct sensor-fidelity hazard. Real robotic perception stacks do not operate through ideal pinhole cameras: they combine wide-angle $120^\circ$--$195^\circ$ surround fisheyes for close-range obstacle awareness, long-focal-length telephotos ($f = 7500$\,px, $z = 300$\,m) for highway braking distances, and rolling-shutter CMOS sensors on moving platforms. Silently dropping millions of contributing pixels ($25.7$M static pixels on SciArt 4K, $2.14$M contributing pairs / $142.5$M blended samples under rolling shutter) or suffering $178\%$ float32 dual-quadric cancellation injects false-negative geometry cutouts directly into synthetic perception training and closed-loop validation.

\textbf{CATCH} (Conservative Analytic Tile Coverage Hierarchy) replaces 7-point UT with a formally verified two-stage GPU- and CPU-portable architecture: a three-tier analytic projection hierarchy paired with tight 4K tile pruning (CenterSpan, rim-corrected affine 3D ray-patch Lagrange cones, $8\times 8$ subtiles, shared-row rolling transforms, and dual-stream work tickets). \ifanon Together with a complementary shared-LOD architecture\else Together with our companion shared-LOD work (PrefixSplat)\fi, CATCH solves the complementary physical-AI systems challenge: \emph{where can every Gaussian contribute across wide-angle, telephoto, and rolling-shutter sensors without losing a single visible pixel?}
\end{cols}
\ifanon
\Panel{More correct than UT, and faster in static 4K on L40S and A10G}{We compare with two versions of 7-point UT, both our own CUDA code. \textbf{Basic UT} is our first version. \textbf{Optimized UT} samples the same seven points but uses every pipeline optimization that CATCH uses: 8$\times$8 draw masks, compact sort keys, and dual-stream scheduling. UT does not block these optimizations. They leave its static image unchanged, so its missed tiles come from the seven samples and not from a slow implementation. \textbf{CATCH can be both more correct and faster}: against optimized UT, one fixed configuration has \textbf{lower median and p95 frame times in all eight} static 4K tests on L40S and A10G, with $3.4\%$--$11.5\%$ faster culling and tile emission. On RTX 5070 Ti and under rolling shutter it adds at most $9.2\%$, and it eliminates UT's $25.78$M differing pixels under 4K rolling shutter.\par\smallskip
{\renewcommand{\arraystretch}{1.13}\noindent\begin{tabular}{@{}l@{\hspace{8pt}}p{.70\linewidth}@{}}
\textbf{\color{blue}01}\enspace\textbf{Fast projection} & 1-load $S^2$ Rayleigh LUT + Minkowski pad skips 6 projections on up to 98.5\% of splats; out-of-line \texttt{ColdEllipsoidSector} covers hard splats (\S\ref{sec:fast}--\S\ref{sec:cold}).\\
\textbf{\color{blue}02}\enspace\textbf{4K tight coverage} & CenterSpan, rim-corrected affine ray-patch cones, $8\times 8$ subtiles, shared-row RS draw, and dual-stream tickets cut 68.9M empty pairs (\S\ref{sec:tight}, \S\ref{sec:eval}).\\
\textbf{\color{blue}03}\enspace\textbf{Verified core} & Centered telephoto dual conics ($4.5\times 10^{-7}$), Cauchy--Binet minors, and 89 zero-dependency Lean~4 theorems across 19 modules (\S\ref{sec:gen}--\S\ref{sec:num}).\\
\end{tabular}}\par\smallskip
{\renewcommand{\arraystretch}{1.10}\noindent\begin{tabular}{@{}l@{\hspace{8pt}}p{.76\linewidth}@{}}
\textbf{Proved} & 89 theorems across 19 zero-dependency Lean~4.37.1 modules (projection bounds, ray-patch cones, scanline-coupled motion, shared-row draw, sort order, tickets; 0 \texttt{sorry}).\\
\textbf{Measured} & Three NVIDIA GPUs (A10G, L40S, RTX 5070 Ti) on static \& rolling-shutter 4K, 42 six-scene L40S workloads, 3 exact-ray oracle views, 274K adversarial and 6.17M stability trials.\\
\textbf{Scope} & Continuous $C^2$ integration, LUT sampling, and float32 rounding are checked empirically; optimized UT stays ahead on static RTX 5070 Ti (all four lenses) and 7/8 RS pairs while dropping 2.14M pairs, and the production renderer's existing culling is faster (\S\ref{sec:eval}).\\
\end{tabular}}}
\Wide{hierarchy}{\art{.96}{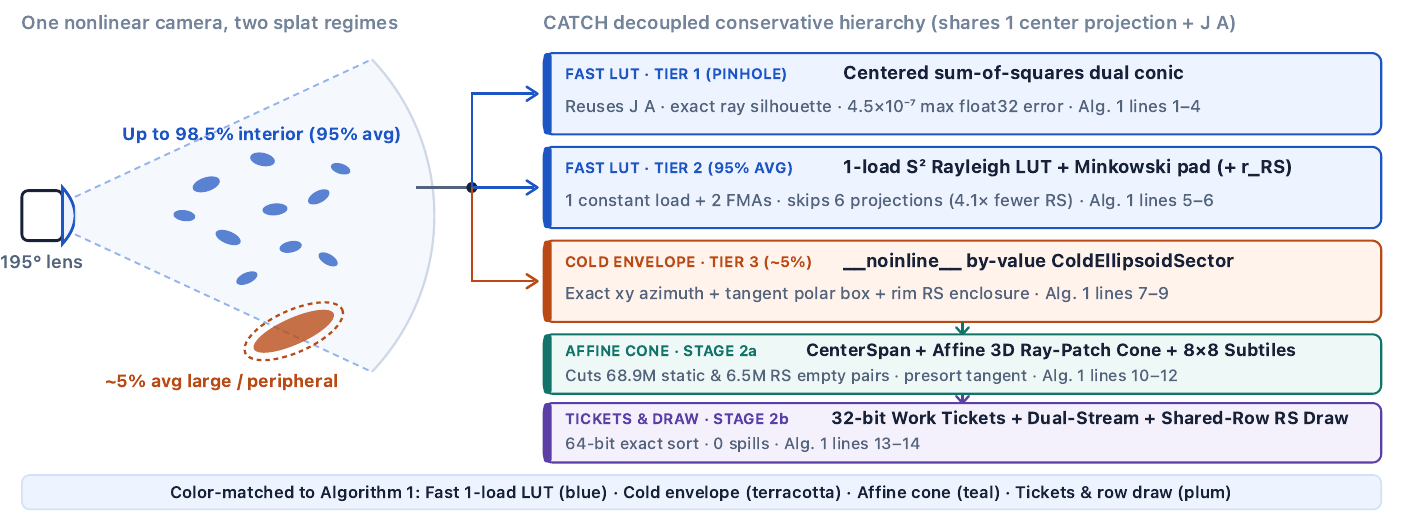}}{CATCH architecture color-matched to Algorithm~1. Stage~1 routes each Gaussian across fast analytic projection (cobalt: pinhole dual conic and 1-load $S^2$ Rayleigh LUT + Minkowski pad) or conservative cold envelope (terracotta: \texttt{ColdEllipsoidSector}). Stage~2 tightens 4K global- and rolling-shutter coverage via CenterSpan, affine 3D ray-patch cones, and $8\times 8$ subtiles (teal), followed by dual-stream work tickets and shared-row rolling-shutter draw (plum).}
% Color-matched Algorithm 1 for CATCH (colors match hierarchy.pdf)
\ifanon
\begin{figure}[!t]
\begingroup\sffamily\fontsize{7.0}{8.5}\selectfont\renewcommand{\arraystretch}{1.11}%
\noindent\textbf{Algorithm 1}\enspace CATCH conservative culling and 4K tile coverage. Tags match Fig.~\ref{hierarchy}.\par\vspace{1.5pt}
{\color{blue!35}\hrule height 0.8pt}\vspace{2pt}
\noindent\textbf{Req:} Gaussians $\mathcal{G}$; camera $\Pi$ (global/RS); LUT \& tile patches.\quad\textbf{Ens:} 0-miss bit-exact RGB.\par\vspace{1.5pt}
{\color{slate!30}\hrule height 0.4pt}\vspace{1.5pt}
\begin{tabular*}{\linewidth}{@{}r@{\hspace{3pt}}p{.70\linewidth}@{\extracolsep{\fill}}r@{}}
{\color{slate}1:} & Project $\mathbf{p}_0$, Jacobian $J(\mathbf{p}_0)$, streaming $B=JA_{\mathrm{filt}}$ & {\fontsize{6.3}{7.5}\selectfont\bfseries\color{blue}\{fast LUT\}}\\
{\color{slate}2:} & Eval $\det(BB^\top)$ via Cauchy--Binet sum of squares & {\fontsize{6.3}{7.5}\selectfont\bfseries\color{blue}\{fast LUT\}}\\
{\color{slate}3:} & \textbf{if} pinhole and $d = c_z^2 - c_{\mathrm{cut}}\norm{\mathbf{r}_z}_2^2 > 10^{-4}c_z^2$ \textbf{then} & {\fontsize{6.3}{7.5}\selectfont\bfseries\color{blue}\{fast LUT\}}\\
{\color{slate}4:} & \enspace Compute centered sum-of-squares dual conic $(\boldsymbol{\mu},\Sigma)$ & {\fontsize{6.3}{7.5}\selectfont\bfseries\color{blue}\{fast LUT\}}\\
{\color{slate}5:} & \textbf{else if} radial ($\alpha \le \alpha_{\max}$) and (global or $\kappa_{\mathrm{RS}}<\kappa_{\max}$) & {\fontsize{6.3}{7.5}\selectfont\bfseries\color{blue}\{fast LUT\}}\\
{\color{slate}6:} & \enspace 1-load $S^2$ Rayleigh $r_{\mathrm{exact}}$ (+ $r_{\mathrm{RS}}$); Minkowski $M(R)$ & {\fontsize{6.3}{7.5}\selectfont\bfseries\color{blue}\{fast LUT\}}\\
{\color{slate}7:} & \textbf{else} & {\fontsize{6.3}{7.5}\selectfont\bfseries\color{orange}\{cold\}}\\
{\color{slate}8:} & \enspace \texttt{\_\_noinline\_\_ ColdEllipsoidSector} (azimuth + polar) & {\fontsize{6.3}{7.5}\selectfont\bfseries\color{orange}\{cold\}}\\
{\color{slate}9:} & \textbf{end if} & {\fontsize{6.3}{7.5}\selectfont\bfseries\color{orange}\{cold\}}\\
{\color{slate}10:} & Map footprint to pixel-center span via CenterSpan & {\fontsize{6.3}{7.5}\selectfont\bfseries\color{teal}\{cone\}}\\
{\color{slate}11:} & Reject empty tiles: affine ray-patch cone \& tangent & {\fontsize{6.3}{7.5}\selectfont\bfseries\color{teal}\{cone\}}\\
{\color{slate}12:} & Compute 4-bit $8{\times}8$ subtile draw masks & {\fontsize{6.3}{7.5}\selectfont\bfseries\color{teal}\{cone\}}\\
{\color{slate}13:} & Pack 32-bit tickets; overlap cull/emit dual streams & {\fontsize{6.3}{7.5}\selectfont\bfseries\color{plum}\{draw\}}\\
{\color{slate}14:} & Sort 64-bit keys; shade exact rays (shared-row RS) & {\fontsize{6.3}{7.5}\selectfont\bfseries\color{plum}\{draw\}}\\
\end{tabular*}\par\vspace{2pt}
{\color{blue!35}\hrule height 0.8pt}%
\endgroup
\label{alg:catch}
\end{figure}
\else
\ifhtmlmode\par\else\par\addvspace{5pt}\noindent\begin{minipage}{\linewidth}\fi
\begingroup\sffamily\footnotesize\renewcommand{\arraystretch}{1.07}%
\noindent\textbf{Algorithm 1}\enspace CATCH: conservative analytic culling and tight 4K tile coverage. Stage tags match the colors of Fig.~\ref{hierarchy}.\par\vspace{2pt}
{\color{blue!35}\hrule height 0.9pt}\vspace{2.5pt}
\noindent\textbf{Require:} 3D Gaussians $\mathcal{G}$; camera $\Pi$ (global or rolling shutter); precomputed LUT and affine tile ray patches\par
\noindent\textbf{Ensure:} Zero-miss tile pairs and bit-identical exact-ray RGB output\par\vspace{2pt}
{\color{slate!30}\hrule height 0.45pt}\vspace{2.5pt}
\begin{tabular*}{\linewidth}{@{}r@{\hspace{5pt}}l@{\extracolsep{\fill}}r@{}}
{\color{slate}1:} & Compute one center projection $\mathbf{p}_0$, Jacobian $J(\mathbf{p}_0)$, and streaming $B=JA_{\mathrm{filt}}$ & {\scriptsize\bfseries\color{blue}\{fast LUT\}}\\
{\color{slate}2:} & Evaluate Mip-Splatting $\det(BB^\top)$ via sum-of-squares Cauchy--Binet minors & {\scriptsize\bfseries\color{blue}\{fast LUT\}}\\
{\color{slate}3:} & \textbf{if} pinhole and $d = c_z^2 - c_{\mathrm{cut}}\norm{\mathbf{r}_z}_2^2 > 10^{-4}c_z^2$ \textbf{then} & {\scriptsize\bfseries\color{blue}\{fast LUT\}}\\
{\color{slate}4:} & \quad Compute centered sum-of-squares dual conic $(\boldsymbol{\mu},\Sigma)$ & {\scriptsize\bfseries\color{blue}\{fast LUT\}}\\
{\color{slate}5:} & \textbf{else if} radial interior ($\alpha \le \alpha_{\max}$) and (global or $\kappa_{\mathrm{RS}} < \kappa_{\max}$) \textbf{then} & {\scriptsize\bfseries\color{blue}\{fast LUT\}}\\
{\color{slate}6:} & \quad Load 1-word $S^2$ Rayleigh pad $r_{\mathrm{exact}}$ (+ Banach $r_{\mathrm{RS}}$); form Minkowski $M(R)$ & {\scriptsize\bfseries\color{blue}\{fast LUT\}}\\
{\color{slate}7:} & \textbf{else} & {\scriptsize\bfseries\color{orange}\{cold envelope\}}\\
{\color{slate}8:} & \quad Dispatch \texttt{\_\_noinline\_\_} \texttt{ColdEllipsoidSector} (exact $xy$ azimuth + polar box) & {\scriptsize\bfseries\color{orange}\{cold envelope\}}\\
{\color{slate}9:} & \textbf{end if} & {\scriptsize\bfseries\color{orange}\{cold envelope\}}\\
{\color{slate}10:} & Map footprint to exact pixel-center tile span $[\mathrm{first},\mathrm{end})$ via CenterSpan & {\scriptsize\bfseries\color{teal}\{affine cone\}}\\
{\color{slate}11:} & Reject empty tiles with affine 3D ray-patch Lagrange cone \& presort tangent & {\scriptsize\bfseries\color{teal}\{affine cone\}}\\
{\color{slate}12:} & Compute 4-bit $8{\times}8$ subtile draw masks inside surviving affine tile patches & {\scriptsize\bfseries\color{teal}\{affine cone\}}\\
{\color{slate}13:} & Pack 32-bit work tickets; overlap Stream~A cull with Stream~B pair emission & {\scriptsize\bfseries\color{plum}\{tickets \& draw\}}\\
{\color{slate}14:} & Sort 64-bit $(\mathrm{tile},\mathrm{depth},\mathrm{id})$ keys; shade exact rays (shared-row RS pairs) & {\scriptsize\bfseries\color{plum}\{tickets \& draw\}}\\
\end{tabular*}\par\vspace{2.5pt}
{\color{blue!35}\hrule height 0.9pt}%
\endgroup
\ifhtmlmode\par\else\end{minipage}\par\addvspace{7pt}\fi
\fi

\else
\Panel{Two questions about 7-point UT}{\textbf{Is it slow, or does it miss tiles?} We compare with two versions of 7-point UT, both our own CUDA code. \textbf{Basic UT} is our first version. \textbf{Optimized UT} samples the same seven points but uses every pipeline optimization that CATCH uses: 8$\times$8 draw masks, compact sort keys, and dual-stream scheduling. UT does not block these optimizations. They leave its static image unchanged, so its missed tiles come from the seven samples and not from a slow implementation.\par\vspace{4pt}
\noindent\textbf{What does full coverage cost?} \textbf{CATCH can be both more correct and faster}: against optimized UT, one fixed configuration has \textbf{lower median and p95 frame times in all eight} static 4K tests on L40S and A10G, with $3.4\%$--$11.5\%$ faster culling and tile emission. On RTX 5070 Ti and under rolling shutter it adds at most $9.2\%$, and it eliminates UT's $25.78$M differing pixels under 4K rolling shutter.}
\WideHere{hierarchy}{\art{.84}{hierarchy}}{CATCH architecture, color-matched to Algorithm~1. Stage~1 uses the fast analytic projection (cobalt) or the conservative cold envelope (terracotta). Stage~2 tightens 4K coverage (teal), then emits tickets and draws (plum).}
\fi
\ifanon\section{Related work}\else\Spread{Prior work}{Related work}\fi
\begin{cols}
\minihead{Gaussian projection and exact-ray rendering}
Standard 3D Gaussian Splatting~\cite{kerbl20233dgs} projects 3D ellipsoids through a local affine EWA Jacobian~\cite{zwicker2001ewa}, introducing perspective distortion away from the optical axis. Optimal Projection~\cite{huang2024optimal} reduces 2D affine error and Fisheye-GS~\cite{liao2024fisheyegs} builds tangent-plane fisheye Jacobians, yet both shade in 2D and remain approximate without conservative bounds. Exact-ray renderers—3DGRT~\cite{moenneloccoz20243dgrt} via hardware ray tracing and 3DGUT~\cite{wu20253dgut} (also in gsplat~\cite{ye2025gsplat}) via tiled 7-sigma-point Unscented Transform~\cite{wan2000ukf} culling—evaluate every Gaussian in 3D along per-pixel rays. CATCH directly replaces 3DGUT's cull pass, removing inline UT on up to 98.5\% of splats (95\% avg) while eliminating its cold-path misses.

\minihead{Dual quadrics and wide-FOV culling}
Projective dual quadrics give exact pinhole ray silhouettes~\cite{sigg2006quadrics} and have been used for tighter pinhole tile culling~\cite{radl2024stopthepop,huang20242dgs}. Classic uncentered forms subtract nearly equal large terms at telephoto focal lengths and large depths; our centered sum-of-squares form eliminates that cancellation while reusing the $J A$ matrix already needed for Mip-Splatting anti-aliasing~\cite{yu2024mipsplatting}. GOFish~\cite{gofish2026} introduces multi-stage per-tile ray rejection for $>200^\circ$ fisheye surface reconstruction. CATCH complements that line with a unified single-pass analytical fast path, closed-form anisotropic cold sector, Brown--Conrady and rolling-shutter bounds, GPU ABI co-design, and Lean~4 proofs.

\minihead{Ellipsoidal calculus and formal verification}
Our division-free Minkowski envelope builds on ellipsoidal calculus~\cite{kurzhanski1997ellipsoidal}, reduced to a two-square identity without eigendecomposition so all 89 core theorems across 19 modules formalize cleanly in Lean~4~\cite{demoura2021lean4} with zero external dependencies.

\end{cols}
\ifanon\else
\ifhtmlmode\else\par\kern-11pt\fi\Panel{What this paper contributes}{{\sffamily\small\renewcommand{\arraystretch}{1.12}\noindent\begin{tabular}{@{}l@{\hspace{12pt}}p{.795\linewidth}@{}}
\textbf{\color{blue}01\enspace Fast projection} & One-load $S^2$ Rayleigh--geodesic LUT + division-free Minkowski pad skips 6 nonlinear projections on up to 98.5\% of splats (4.1$\times$ fewer under rolling shutter); out-of-line \texttt{ColdEllipsoidSector} covers hard peripheral splats (\S\ref{sec:fast}, \S\ref{sec:cold}).\\
\textbf{\color{blue}02\enspace 4K tight coverage} & Exact CenterSpan bounds, rim-corrected affine 3D ray-patch Lagrange cones, $8\times 8$ subtiles, shared-row RS transforms, and dual-stream tickets cut 68.9M empty static pairs and 6.5M rolling-shutter pairs (\S\ref{sec:tight}, \S\ref{sec:eval}).\\
\textbf{\color{blue}03\enspace Verified core} & Centered telephoto dual conics ($4.5\times 10^{-7}$ vs.\ 178\%), streaming Cauchy--Binet minors, factored tile slides, and 89 zero-dependency Lean~4.37.1 theorems across 19 modules (\S\ref{sec:gen}, \S\ref{sec:num}).\\
\end{tabular}}\par\smallskip
{\sffamily\small\renewcommand{\arraystretch}{1.13}\noindent\begin{tabular}{@{}l@{\hspace{12pt}}p{.87\linewidth}@{}}
\textbf{Proved} & 89 zero-dependency Lean~4.37.1 theorems across 19 modules (\texttt{SkipUTBounds} + \texttt{CatchBounds}) covering exact algebraic projection, affine ray-patch cones, scanline-coupled rolling motion, shared-row draw, 64-bit sort order, and 32-bit ticket arithmetic (0 \texttt{sorry}).\\
\textbf{Measured} & Three NVIDIA GPUs (L40S, A10G, RTX 5070 Ti) on static \& rolling-shutter 4K SciArt, 42 six-scene L40S workloads, 80 C++20 wide-lens views (16.76M splats), 274,431 adversarial float32 trials, and 6.17M stability trials.\\
\textbf{Scope} & Continuous $C^2$ lens integration, host LUT sampling ($64$ subdivisions $\times 1.005$ guard), and float32 rounding are validated empirically rather than inside Lean; optimized UT remains faster on static RTX 5070 Ti (all four lenses) and 7/8 rolling-shutter GPU--lens pairs while dropping 2.14M contributing pairs, the production renderer's existing culling is faster, and five 1-LSB static off-axis patch differences remain under trace (\S\ref{sec:eval}).\\
\end{tabular}}}
\ifhtmlmode\else\kern-9pt\fi
\fi

\ifanon\section{Exact-ray decoupling and the zero-miss contract}\else\ifhtmlmode\section{Exact-ray decoupling and the zero-miss contract}\else\vspace{10pt}\markboth{Decoupling}{}\refstepcounter{section}\pdfbookmark[1]{Exact-ray decoupling}{sp\thesection}\secname{Exact-ray decoupling and the zero-miss contract}\vspace{4pt}\fi\fi
\begin{cols}
Consider a camera-space 3D Gaussian with center $\mathbf{p}_0 \in \mathbb{R}^3$, orientation $R \in SO(3)$, anti-aliased scales $\mathbf{s} = (s_x, s_y, s_z) > 0$, and energy-compensated opacity $\alpha_0 \in (0, 1]$~\cite{yu2024mipsplatting}. Along any unit ray $\hat{\mathbf{d}} \in S^2$ unprojected from pixel $(u, v)$, exact 3D ray evaluation~\cite{moenneloccoz20243dgrt,wu20253dgut} attains peak response $\alpha_0 \exp(-\tfrac{1}{2}\rho_{\min}^2)$ at ray depth $t^* > 0$. A pixel contributes to 8-bit rendering only when $\alpha \ge 1/255$, meaning its ray intersects the closed support ellipsoid
\begin{equation}
  \mathcal{E}_k = \{\mathbf{p}_0 + A\mathbf{v} : \norm{\mathbf{v}}_2 \le 1\}, \quad A = \sqrt{c_{\mathrm{cut}}}\,R\operatorname{diag}(\mathbf{s}),
  \label{eq:ellipsoid}
\end{equation}
with $c_{\mathrm{cut}} = 2\ln(255\alpha_0) \le 2\ln 255 \approx 11.083$ ($\sqrt{2\ln 255} \approx 3.32904$).

\minihead{Zero-miss tile contract}
Let $\Pi : \Omega \subset \mathbb{R}^3 \to \mathbb{R}^2$ denote the camera's forward projection (inverse of ray unprojection). Any 2D cull envelope $\mathcal{F} \subset \mathbb{R}^2$ satisfying $\Pi(\mathcal{E}_k \cap \Omega) \subseteq \mathcal{F}$ guarantees \emph{bit-identical rendered RGB} on the exact 3D-ray draw pass: every tile containing a contributing ray tests the splat, while any false-positive tile merely evaluates $\alpha < 1/255$ and skips blending without changing a single pixel value.
\end{cols}

\Spread{Fast path}{Zero-heuristic radial fast path}\label{sec:fast}
\begin{cols}
Write any central radially symmetric lens as
\begin{equation}
  \Pi(\mathbf{p}) = \mathbf{c}_p + F\,\Phi(\hat{\mathbf{p}}), \qquad \Phi(\theta,\phi) = g(\theta)\,\hat{\mathbf{u}}_\perp(\phi),
  \label{eq:radial}
\end{equation}
where $\hat{\mathbf{p}} = \mathbf{p}/\norm{\mathbf{p}}_2 \in S^2$, $\theta = \operatorname{atan2}(\norm{\mathbf{p}_{xy}}, p_z) \in [0, \theta_{\max}]$, $\hat{\mathbf{u}}_\perp = (\cos\phi, \sin\phi)^\top$, $F \in \mathbb{R}^{2\times 2}$ has row-norm bound $f_{\max} = \max(|F_{00}|+|F_{01}|, |F_{10}|+|F_{11}|)$, and $h(\theta) := g(\theta)/\sin\theta$ extends smoothly at $\theta = 0$. Let $d_0 = \norm{\mathbf{p}_0}_2$, $\delta = \sqrt{c_{\mathrm{cut}}}\max(s_x, s_y, s_z)$, and angular radius $\alpha = \delta/d_0 < 1$.

\minihead{Exact $S^2$ great-circle remainder}
Any segment $\mathbf{p}(t) = \mathbf{p}_0 + t\Delta\mathbf{p}$ ($t \in [0, 1]$, $\norm{\Delta\mathbf{p}}_2 \le \delta$) maps under normalization onto a unit-speed great circle $\gamma(\psi(t))$ on $S^2$ with $\psi' = \norm{\Delta\mathbf{p}_\perp}/d(t)$ and $\psi'' = -2(\Delta\mathbf{p}\cdot\hat{\mathbf{p}})\psi'/d(t)$, where $d(t) \ge d_0(1-\alpha)$. Decomposing its tangent into meridian and azimuth components $\mathbf{T} = T_\theta\mathbf{e}_\theta + T_\phi\mathbf{e}_\phi$ and applying the $S^2$ geodesic equations gives three smooth, pole-free curvature invariants:
\begin{equation}
  c_1 = g'', \;\; c_2 = \frac{g'\cos\theta\sin\theta - g}{\sin^2\theta}, \;\; c_3 = \frac{g'\sin\theta - g\cos\theta}{\sin^2\theta}.
\end{equation}
Maximizing over $T_\theta^2 + T_\phi^2 = 1$ gives $M_1(\theta) = \max(|g'(\theta)|, |h(\theta)|)$ and, setting $a = \tfrac{1}{2}(c_1+c_2)$, $b = \tfrac{1}{2}(c_1-c_2)$,
\begin{equation}
  M_2(\theta) = \begin{cases}
    |c_3|\sqrt{1 + \dfrac{a^2}{c_3^2 - b^2}}, & \text{if } c_3^2>b^2,\, |ab|<c_3^2-b^2, \\[5pt]
    \max(|c_1|, |c_2|), & \text{otherwise}.
  \end{cases}
\end{equation}
Over the reachable interval $I = [\max(0,\theta_0 - \arcsin\alpha),\, \theta_0 + \arcsin\alpha]$, letting $\overline{M}_1 = \sup_I M_1$, $\overline{M}_2 = \sup_I M_2$, and applying the top Rayleigh eigenvalue of $\bigl[\begin{smallmatrix}0 & \overline{M}_1\\ \overline{M}_1 & \overline{M}_2\end{smallmatrix}\bigr]$ (Lean~4: \texttt{rayleigh\_quad\_bound}) bounds the Taylor remainder $R_2 = \int_0^1 (1-t)\,\frac{d^2}{dt^2}\Pi(\mathbf{p}(t))\,dt$:
\begin{equation}
  \norm{\Pi(\mathbf{p}_0+\Delta\mathbf{p}) - (\Pi(\mathbf{p}_0) + J\Delta\mathbf{p})}_2 \le r_{\mathrm{exact}},
\end{equation}
where
\begin{equation}
  r_{\mathrm{exact}} := f_{\max}\,\frac{\overline{M}_2 + \sqrt{\overline{M}_2^2 + 4\overline{M}_1^2}}{4\,(1-\alpha)^2}\,\alpha^2.
  \label{eq:rexact}
\end{equation}
On Equidistant ($g(\theta)=\theta$, $\alpha=0.02$), $r_{\mathrm{exact}}/(f_{\max}\alpha^2)$ is $0.524$ at $\theta_0=0$ ($2.9\times$ tighter than empirical $1.5$), yet climbs to $6.71$ at $\theta_0 = 2.55$\,rad—exceeding $1.5\,g'(\theta)$ by $4.5\times$ and crossing even $1.5\,h(\theta)$ past $2.60$\,rad (Fig.~\ref{minkowski}B).

\minihead{One-load host lookup table}
Because $C_{\mathrm{lens}}(\theta_0)$ depends only on $\theta_0$ once the camera and ceiling $\alpha_{\max} = 0.04$\,rad are configured, we bake a 128-entry constant-memory table \texttt{pad\_\allowbreak coeff\_\allowbreak lut[128]} storing the sampled bin maximum (64 subdivisions per padded interval $[\theta_i - \arcsin\alpha_{\max}, \theta_{i+1} + \arcsin\alpha_{\max}]$, multiplied by a $1.005$ safety guard) uniformly for Equidistant, Kannala--Brandt~\cite{kannala2006generic}, F-Theta, and Double-Sphere~\cite{usenko2018doublesphere} lenses. Runtime evaluation of $r_{\mathrm{exact}} + \varepsilon_{\mathrm{fp}}$ ($\varepsilon_{\mathrm{fp}} = 0.01$\,px for float32 ULP drift) costs \emph{one constant load and two FMAs}.

\minihead{Division-free Minkowski disk pad}
Given $B_k = \sqrt{c_{\mathrm{cut}}}J(\mathbf{p}_0)A_{\mathrm{filt}}$, $\Sigma_k = B_k B_k^\top$, pad radius $r > 0$, and any $R > 0$, define
\begin{equation}
  M(R) := \left(1 + \frac{r}{R}\right)\Sigma_k + r(r + R)\,I_2.
  \label{eq:minkowski}
\end{equation}
Set $a = 1 + r/R$, $b = r(r+R)$ (so $1/a + r^2/b = 1$), and $\mathbf{w} = M(R)^{-1}\mathbf{z}$ for any $\mathbf{z} = B_k\mathbf{v} + \mathbf{e}$ with $\norm{\mathbf{v}}_2 \le 1$, $\norm{\mathbf{e}}_2 \le r$. Expanding two non-negative squares gives
\[
  0 \le \frac{1}{a}\norm{\mathbf{v} - a B_k^\top\mathbf{w}}_2^2 + \frac{1}{b}\norm{\mathbf{e} - b\mathbf{w}}_2^2 \le 1 - \mathbf{z}^\top M(R)^{-1}\mathbf{z}
\]
(Lean~4: \texttt{minkowski\_\allowbreak disk\_\allowbreak pad\_\allowbreak contains}). Containment holds for \emph{any} rank (including flat rank-1 splats) and \emph{any} $R > 0$, so float32 rounding in $R = \sqrt{c_{\mathrm{cut}}\max(\Sigma_{J,xx},\Sigma_{J,yy})}$ can never compromise soundness, while choosing $R = \sqrt{\lambda_{\max}(\Sigma_k)}$ attains exact $(R+r)^2$ major-axis tightness (Fig.~\ref{minkowski}A).
\end{cols}
\Wide{minkowski}{\art{.96}{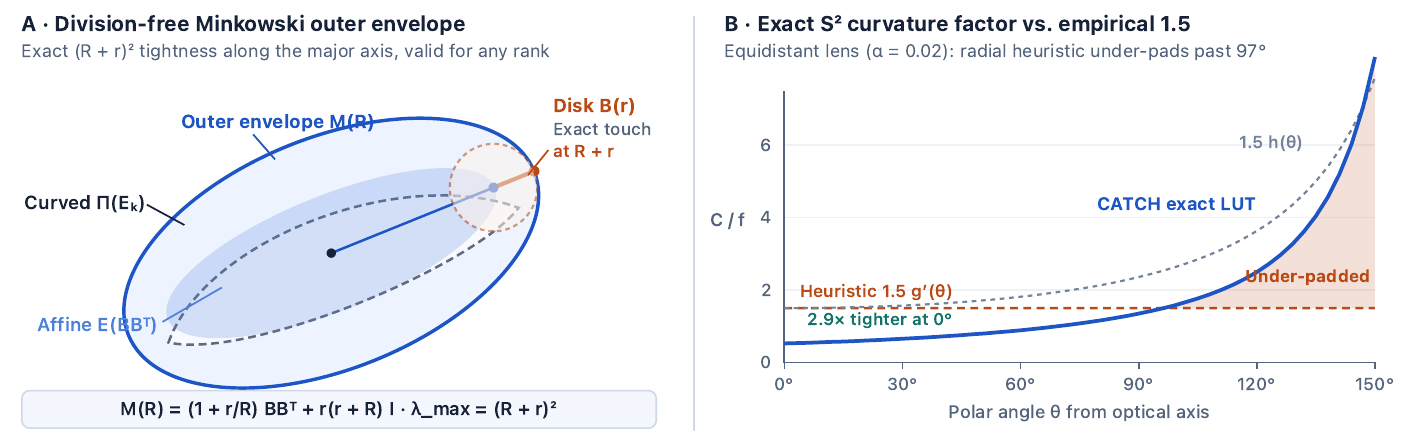}}{Left: geometric proof of the division-free Minkowski envelope $M(R)$, touching the curvature disk $B(r)$ with zero major-axis slack. Right: exact $S^2$ Rayleigh--geodesic factor on an Equidistant lens ($\alpha = 0.02$), showing why empirical $1.5\,g'(\theta)$ over-pads near the center yet under-pads past $97^\circ$.}

\Spread{Cold sector}{Provably conservative cold path}\label{sec:cold}
\begin{cols}
Fixing only the fast path still leaves every UT-based hybrid vulnerable: on wide fisheye views, all five UT baselines—including \texttt{ExactLutColdUT}—produce identical tile cutouts because every one falls back to 7-point UT on the hard cold splats (Table~\ref{tab:oracle}). We replace cold UT completely with \texttt{ColdEllipsoidSector}, a closed-form, zero-iteration conservative bound for any 3D ellipsoid $\mathcal{E}_k = \{\mathbf{p}_0 + M\mathbf{u} : \norm{\mathbf{u}}_2 \le 1\}$ ($M = \sqrt{c_{\mathrm{cut}}}A_{\mathrm{filt}}$) valid up to $360^\circ$ FOV:

\minihead{1. Origin check and exact azimuth}
Nine multiplies check $\norm{A_{\mathrm{filt}}^{-1}\mathbf{p}_0}_2^2 \le c_{\mathrm{cut}}$ (origin inside $\mathcal{E}_k$, conservatively returning full FOV). Otherwise, projecting $\mathcal{E}_k$ onto the $xy$-plane in radial/tangential basis $(\hat{\mathbf{e}}_r, \hat{\mathbf{e}}_\phi)$ yields an exact 2D dual conic with tangents $u = \tan\Delta\phi$ solving $(\rho_0^2 - \Sigma_{rr})u^2 + 2\Sigma_{r\phi}u \allowbreak - \Sigma_{\phi\phi} = 0$ (Lean~4: \texttt{azimuth\_\allowbreak dual\_\allowbreak conic\_\allowbreak sound}), giving exact $[\phi_{\min}, \phi_{\max}]$ with zero slack.

\minihead{2. Anisotropy-tight tangent-plane polar bounds}
Form the ray-aligned orthonormal frame $\mathbf{w}_3 = \hat{\mathbf{p}}_0$, $\mathbf{w}_1 = \mathbf{e}_\theta$, $\mathbf{w}_2 = \mathbf{e}_\phi$ and transform $\mathcal{E}_k$ into $m_i = M^\top \mathbf{w}_i$. Whenever $d_{\mathrm{hem}} = d_0^2 - \norm{m_3}_2^2 > 0$, Lagrange dual-quadric maximization on the tangent plane $t_i = (\mathbf{w}_i\cdot\mathbf{p})/(\mathbf{w}_3\cdot\mathbf{p})$ gives exact tight intervals $t_i \in [(-m_i\cdot m_3 \pm \sqrt{d_0^2\norm{m_i}^2 - \norm{m_i\times m_3}^2})/d_{\mathrm{hem}}]$ (Lean~4: \texttt{ray\_\allowbreak aligned\_\allowbreak box\_\allowbreak sound}). Because $\cos\theta(t_1,t_2) = (\cos\theta_0 - t_1\sin\theta_0)/\sqrt{1+t_1^2+t_2^2}$, its exact extrema over the box lie at $t_2^2 \in \{s_{\min}, s_{\max}\}$ and $t_1 \in \{t_{1,\min}, t_{1,\max}, -(1+t_2^2)\tan\theta_0\}$ (six evaluations, exact even across $\theta = 0, \pi$). If $\theta_{\min} > \theta_{\max}^{\mathrm{lens}}$, the splat culls cleanly.

\minihead{3. Direct pixel-box tile binning}
Mapping $[g(\theta_{\min}), g(\theta_{\max})]\times[\phi_{\mathrm{mid}}\pm\Delta\phi]$ through the exact linear row extremum produces a tight pixel box $[u_0, u_1]\times[v_0, v_1]$ that is $2.7\times$ smaller than a circumscribing sphere cone (Fig.~\ref{cold_sector}), avoiding the $\sqrt{2}^2 = 2\times$ inflation of wrapping a box in a corner-passing ellipse.
\end{cols}
\Wide{cold_sector}{\art{.96}{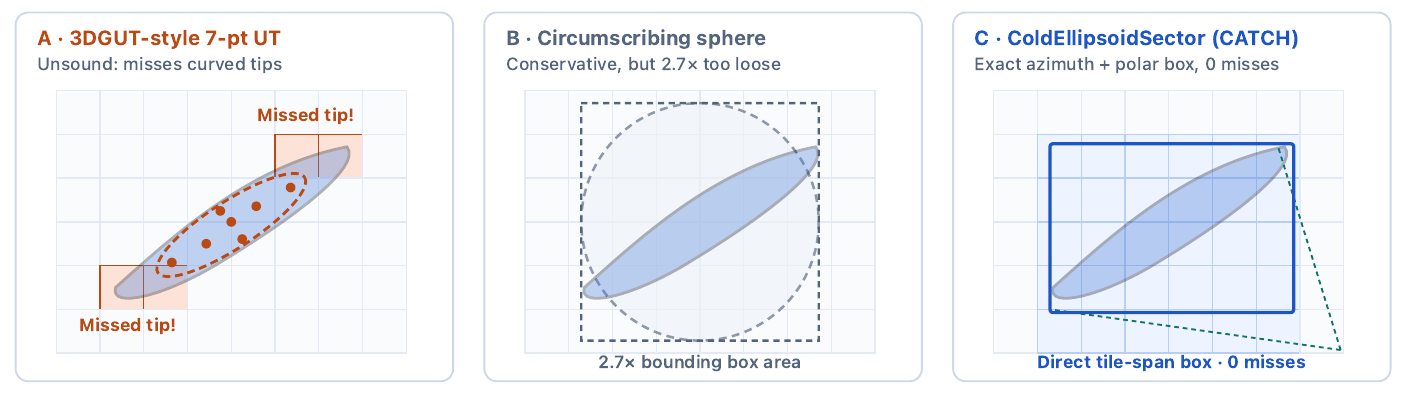}}{Left: 3DGUT-style 7-point UT misses both curved tips of a tilted peripheral ellipsoid. Center: a circumscribing sphere is conservative but wastes $2.7\times$ box area. Right: \texttt{ColdEllipsoidSector} bounds azimuth and polar extent analytically and feeds directly into our 4K tight coverage stage (\S\ref{sec:tight}).}

\Spread{4K coverage}{4K tight tile coverage, \texorpdfstring{8$\times$8}{8x8} subtiles, and dual-stream emission}\label{sec:tight}
\begin{cols}
Direct box binning of \texttt{ColdEllipsoidSector} already wins GPU culling on every scene, yet at 4K resolution ($3840\times 2160$), each axis-aligned cold box encloses $9\times$ more $16\times 16$ tiles than at $1280\times 960$. On large tilted foreground splats in \emph{Train} and \emph{SciArt}, $97.7\%$ of the extra pairs emitted by an unpruned box are completely empty (Fig.~\ref{ray_patch_4k}A), inflating radix sorting and drawing enough to outweigh cull savings. CATCH closes that gap completely through four Lean~4--verified mechanisms without losing a single valid ray hit:

\minihead{1. Exact pixel-center tile spans (CenterSpan)}
Standard pixel-edge binning ($\lfloor \mathrm{lo}/16\rfloor$ to $\lfloor \mathrm{hi}/16\rfloor + 1$) submits a tile whenever a footprint grazes its border—even if it falls short of the tile's first pixel center at $16t + 0.5$. For one centered sample per pixel $(x + 0.5, y + 0.5)$ and a closed footprint interval $[\mathrm{lo}, \mathrm{hi}]$, the exact conservative tile range $[\mathrm{first}, \mathrm{end})$ is
\begin{equation}
  \mathrm{first} = \left\lceil \frac{\mathrm{lo} - 15.5}{16} \right\rceil, \qquad
  \mathrm{end} = \left\lfloor \frac{\mathrm{hi} - 0.5}{16} \right\rfloor + 1,
  \label{eq:centerspan}
\end{equation}
clamped to $[0, \mathrm{tileCount}]$. Applied uniformly to fast Minkowski ellipses and cold sector boxes, CenterSpan improves GPU frame time on \textbf{42/42} single-camera L40S workloads (\textbf{126/126} individual pose medians; $-4.73\%$ median, up to $-8.38\%$ / $-2.13$\,ms) with \textbf{zero} differing RGB8 pixels and \textbf{zero} lost valid ray hits across every removed pair.

\minihead{2. Affine 3D ray-patch Lagrange cone culling}
For any Gaussian with whitened center $\mathbf{x} = A_{\mathrm{filt}}^{-1}\mathbf{p}_0$ ($\norm{\mathbf{x}}_2^2 = m > c_{\mathrm{cut}}$), a pixel ray $\mathbf{r} = A_{\mathrm{filt}}^{-1}\hat{\mathbf{d}}$ intersects $\mathcal{E}_k$ only if $\mathbf{x}\cdot\mathbf{r} > 0$ and the Lagrange cross-product cone inequality holds:
\begin{equation}
  (m - c_{\mathrm{cut}})\,\norm{\mathbf{x}\times\mathbf{r}}_2^2 \le c_{\mathrm{cut}}\,(\mathbf{x}\cdot\mathbf{r})^2
  \label{eq:cone}
\end{equation}
(Lean~4: \texttt{CATCH.\allowbreak tile\_\allowbreak keeps\_\allowbreak hit}). Rather than assuming lens smoothness between pixels, we precompute an \emph{affine 3D ray patch} per tile once per camera calibration: every sampled pixel ray $\hat{\mathbf{d}}$ in tile $(c, r)$ satisfies $\hat{\mathbf{d}} \in \mathbf{m} + p\mathbf{u} + q\mathbf{v} \pm e$ for $p, q \in [-1, 1]$ (Lean~4: \texttt{CATCH.\allowbreak patch\_\allowbreak keeps\_\allowbreak hit}). Precomputing the four splat rows (\texttt{crossRow}, \texttt{dotRow}) turns per-tile rejection into four linear interval evaluations—combined with quadrant-mirrored corner checks (\texttt{CATCH.\allowbreak keep\_\allowbreak corner}) and tangent-line clipping (\texttt{CATCH.\allowbreak tangent}) for fast ellipses. On Train Gaussian \#525182 (Fig.~\ref{ray_patch_4k}A), UT keeps 256 tiles while \emph{missing 49 valid tiles}; unpruned CATCH+CenterSpan keeps 759; CATCH keeps \textbf{289 tiles with zero misses}. Across 12 SciArt 4K views, this eliminates \textbf{68.94M} empty tile pairs (net $-68.86$M), pushing CATCH strictly \emph{below} UT in sorted pairs (\textbf{93.67M vs.\ 94.18M}).

\minihead{3. 8$\times$8 subtile draw masks}
Each surviving $16\times 16$ tile splits into four $8\times 8$ subtiles with exact coordinate centers $\pm 8/15$ and half-widths $7/15$ inside the same affine ray patch (Lean~4: \texttt{CATCH.\allowbreak subtile\_\allowbreak coord}, \texttt{CATCH.\allowbreak cell}), packing a 4-bit active mask alongside each pair. During rasterization, inactive $8\times 8$ quadrants skip ray evaluation entirely—avoiding \textbf{160.16M} empty subtile tests across 12 SciArt 4K views with zero lost hits.

\minihead{4. Bit-exact sort keys and dual-stream work tickets}
To eliminate the remaining $+0.115$\,ms pair-emission gap, we pack each multi-tile splat into a 32-bit work ticket (\texttt{Emit.\allowbreak tag}, \texttt{Emit.\allowbreak span}) partitioned into 256-tile chunks (\texttt{Emit.\allowbreak parts}) and overlap culling on Stream~A with pair emission on Stream~B across monotone scene partitions (\texttt{Emit.\allowbreak endpoints}), while preserving exact 64-bit $(\mathrm{tile},\allowbreak\mathrm{depth},\allowbreak\mathrm{id})$ sort order (\texttt{PairOrder.\allowbreak order}, \texttt{PairOrder.\allowbreak repair\_\allowbreak rank}). This removes 73\% of exposed emission overhead ($+0.115 \to +0.031$\,ms), making combined cull+emit finish $0.108$\,ms faster than optimized UT.
\end{cols}
\Wide{ray_patch_4k}{\art{.96}{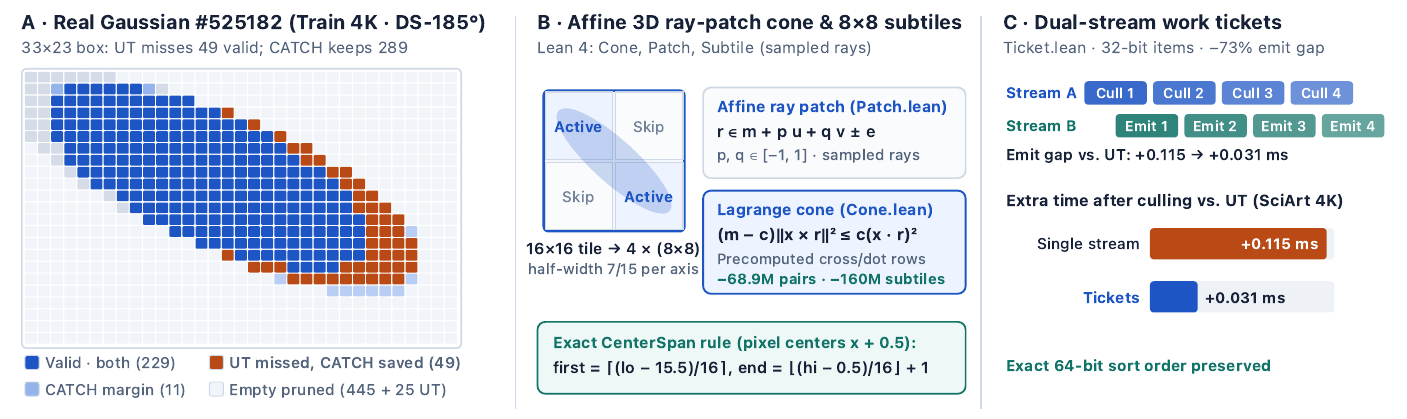}}{CATCH 4K tight coverage. A: actual $33\times 23$ tile matrix of Gaussian \#525182 on Train 4K Double-Sphere $185^\circ$—UT drops 49 valid rim tiles (orange), unpruned CATCH+CenterSpan emits 759 box tiles, and CATCH keeps 289 tiles with zero misses. B: Lean~4--verified affine 3D ray-patch Lagrange cone, $8\times 8$ subtile masks, and exact CenterSpan bounds. C: dual-stream 32-bit work tickets cut exposed emission overhead by $73\%$ on SciArt 4K.}

\Spread{Generalization}{Pinhole dual conics, tangential distortion, and rolling shutter}\label{sec:gen}
\begin{cols}
\minihead{Centered sum-of-squares pinhole dual conic}
On global-shutter pinhole cameras whenever $d = c_z^2 - c_{\mathrm{cut}}\norm{\mathbf{r}_z}_2^2 > 10^{-4}c_z^2$ (with $\mathbf{r}_z$ the third row of $A_{\mathrm{filt}}$), standard uncentered dual quadrics~\cite{sigg2006quadrics} evaluate $c_x^2 - c_{\mathrm{cut}}\norm{\mathbf{r}_x}^2$ and cancel catastrophically at long focal lengths (up to $178\%$ error and negative variance at $f=7500$\,px, $z=300$\,m). Shifting to the projected center $\boldsymbol{\mu}_0 = \pi(\mathbf{p}_0)$ and reusing $B = J(\mathbf{p}_0)A_{\mathrm{filt}}$ cancels the quadratic center terms identically (Lean~4: \texttt{centered\_\allowbreak dual\_\allowbreak conic\_\allowbreak cov\_\allowbreak identity}, \texttt{dual\_\allowbreak conic\_\allowbreak sound}):
\begin{equation}
  \boldsymbol{\mu} = \boldsymbol{\mu}_0 - \frac{c_{\mathrm{cut}}}{d}\mathbf{g}, \qquad
  \Sigma = \frac{1}{d}\!\left[Q^\top Q + \frac{c_{\mathrm{cut}}}{d}\mathbf{g}\mathbf{g}^\top\right],
  \label{eq:centered_dc}
\end{equation}
where $Q = c_z B^\top$ and $\mathbf{g} = c_z B\mathbf{r}_z^\top$ for row vector $\mathbf{r}_z$, making each diagonal entry a strict sum of squares, capturing exact silhouette rays on $110^\circ$ wide pinhole views where affine EWA misses 99.3\% (Fig.~\ref{dual_conic_rs}A) while keeping float32 error below $4.5\times 10^{-7}$.

\minihead{Brown--Conrady tangential and prism distortion}
Tangential terms $(2p_1 xy + p_2(r^2+2x^2),\, p_1(r^2+2y^2) + 2p_2 xy)$ are purely quadratic in normalized image coordinates, so their exact Hessian operator norm is globally constant: $H_{\mathrm{tang}} = \sqrt{40(p_1^2 + p_2^2)}$ (with thin-prism terms adding $\sqrt{8(s_1^2+s_2^2+s_3^2+s_4^2)}$). Combining radial and tangential second-derivative bounds feeds straight into the exact same Minkowski pad~\eqref{eq:minkowski}.

\minihead{Rolling-shutter Banach contraction}
Under row-dependent rolling shutter $\mathbf{p}(\tau(v)) = \mathbf{p}(t_0) + \Delta\mathbf{p}_{\mathrm{rel}}(\tau(v))$ with camera readout rate $\tau_r$ and Lipschitz motion bound $L_v = \sup_{\tau}\norm{\dot{\mathbf{p}}_{\mathrm{rel}}}_2$, the scanline fixed-point map $v \mapsto \Pi_v(\mathbf{p}(\tau(v)))$ is a contraction whenever $\kappa_{\mathrm{RS}} := \tau_r\cdot (f_{\max}\overline{M}_1/(d_0(1-\alpha))) \cdot L_v < 1$. By the Banach fixed-point theorem (Lean~4: \texttt{rolling\_\allowbreak shutter\_\allowbreak banach\_\allowbreak bound}), every moving point stays within
\begin{equation}
  r_{\mathrm{RS}} = \frac{\kappa_{\mathrm{RS}}}{1 - \kappa_{\mathrm{RS}}}\left(\sqrt{c_{\mathrm{cut}}\Sigma_{J,vv}} + r_{\mathrm{static}}\right),
  \label{eq:rs}
\end{equation}
adding directly into $r_{\mathrm{total}} = r_{\mathrm{static}} + r_{\mathrm{RS}} + \varepsilon_{\mathrm{fp}}$ inside~\eqref{eq:minkowski} (Fig.~\ref{dual_conic_rs}B), while $\kappa_{\mathrm{RS}} \ge \kappa_{\max}$ dispatches to a cold swept time box.
\end{cols}
\Wide{dual_conic_rs}{\art{.96}{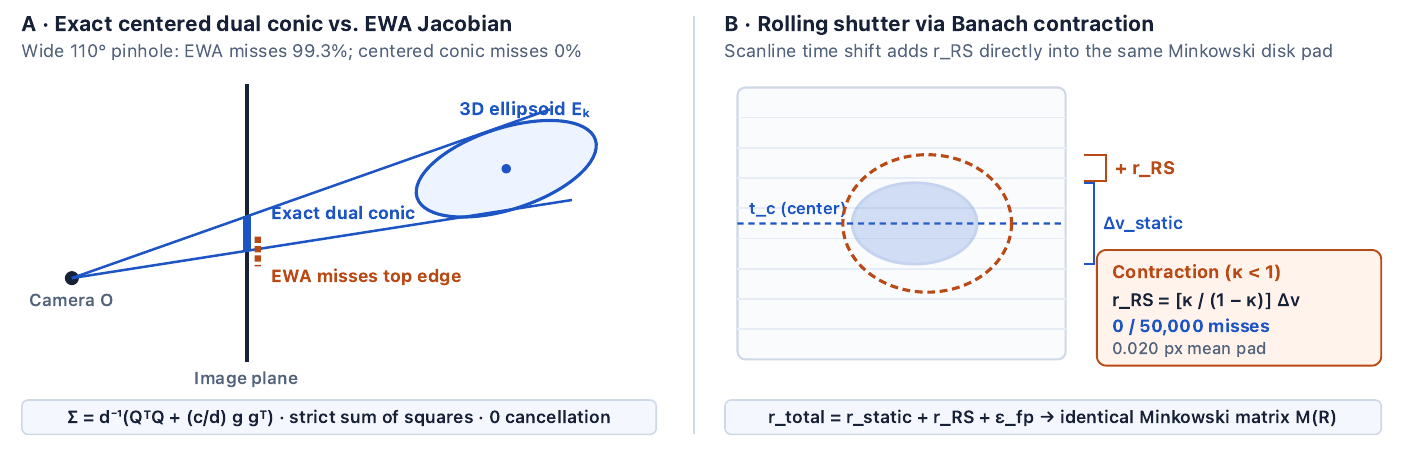}}{Left: on a wide $110^\circ$ pinhole camera, affine EWA Jacobians clip shifted rays while CATCH's centered sum-of-squares dual conic matches exact ray tangents with zero float32 cancellation. Right: rolling-shutter scanline motion adds a closed-form Banach contraction radius $r_{\mathrm{RS}}$ directly into the identical Minkowski disk pad.}

\Spread{Numerics and proofs}{Numerical stability and 89 Lean~4 theorems}\label{sec:num}
\begin{cols}
\minihead{Streaming Cauchy--Binet and factored tile slides}
Mip-Splatting energy compensation~\cite{yu2024mipsplatting} requires $[\det(\Sigma_{\mathrm{raw}})/\det(\Sigma_{\mathrm{filt}})]^{1/2}$ where $\Sigma = JAA^\top J^\top$. Computing $\Sigma_{xx}\Sigma_{yy}-\Sigma_{xy}^2$ cancels to negative or zero on thin splats. Streaming $B = J R\operatorname{diag}(\mathbf{s})$ one column at a time and applying $\det(BB^\top) = m_{01}^2 + m_{02}^2 + m_{12}^2$ (Lean~4: \texttt{cauchy\_\allowbreak binet\_\allowbreak 2x3}) eliminates all 122,703 determinant failures across 6.17M real Gaussians\ifanon\else\ (Fig.~\ref{cauchy_tile}A)\fi. Likewise, factoring $\Sigma^{-1}$ into $\frac{\Sigma_{yy}}{\det}(\Delta x - \frac{\Sigma_{xy}}{\Sigma_{yy}}\Delta y)^2 + \frac{1}{\Sigma_{yy}}\Delta y^2$ (\texttt{factored\_\allowbreak tile\_\allowbreak quad\_\allowbreak exact}) removes all 7,006 thin-axis tile errors\ifanon\else\ (Fig.~\ref{cauchy_tile}B)\fi, while single-round IEEE-754 intrinsics (\texttt{\_\_fmaf\_\allowbreak rn}, \texttt{\_\_fsqrt\_\allowbreak rn}) keep count and gather passes bit-identical.

\minihead{Unified zero-dependency Lean~4.37.1 proof suite}
All \textbf{89 core theorems} across \textbf{19 zero-dependency Lean~4.37.1 modules} (\texttt{SkipUT\allowbreak Bounds} 5 modules / 29 theorems + \texttt{Catch\allowbreak Bounds} 14 modules / 60 theorems; Table~\ref{tab:lean}) compile cleanly via \texttt{lake build} in $\sim 4$\,s with zero \texttt{sorry} and standard axioms only (\texttt{[propext, Classical.\allowbreak choice, Quot.\allowbreak sound]}). We distinguish formal scope clearly: the Lean modules verify exact algebraic, rational, and integer-word theorems (covering static projection, affine ray-patch cones, scanline-coupled rolling motion, rim-corrected sensor enclosures, shared-row draw, 64-bit sort order, and 32-bit tickets), whereas continuous $C^2$ integration, sampled LUT construction ($64$ subdivisions $\times 1.005$ guard), and float32 rounding are validated empirically across 274,431 adversarial trials and three NVIDIA GPUs.
\end{cols}
\ifanon\else\Wide{cauchy_tile}{\art{.96}{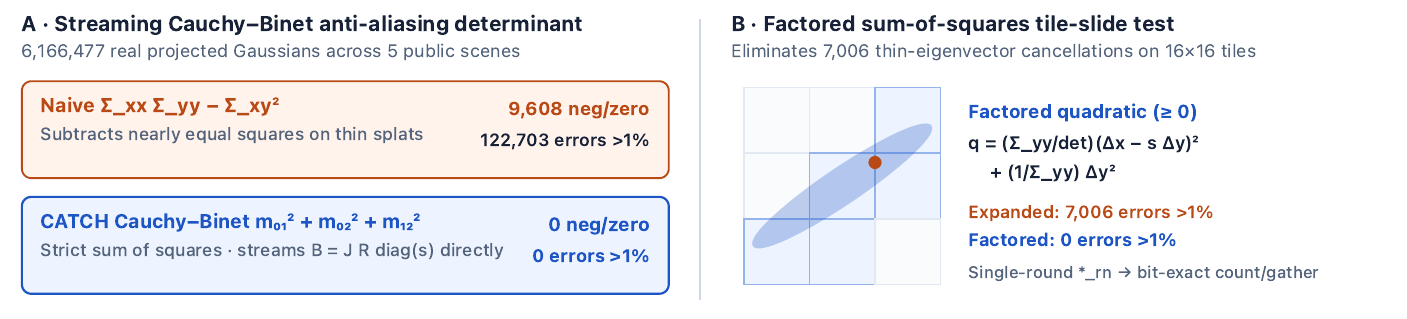}}{Left: across 6.17M real projected Gaussians, naive $\Sigma_{xx}\Sigma_{yy}-\Sigma_{xy}^2$ fails 122,703 times (9,608 negative/zero), whereas streaming Cauchy--Binet has zero errors. Right: factoring the tile quadratic as a sum of squares eliminates all 7,006 thin-eigenvector cancellations.}\fi
\Data{tab:lean}{\footnotesize\tabwide{l r p{.30\linewidth} p{.37\linewidth}}{Library / Modules & Thms & Key verified theorems (89 total) & Core formal guarantee\\\midrule
\texttt{SkipUTBounds} (5 mods) & 29 & \raggedright\texttt{cauchy\_\allowbreak binet\_\allowbreak 2x3}, \texttt{rayleigh\_\allowbreak quad\_\allowbreak bound}, \texttt{minkowski\_\allowbreak disk\_\allowbreak pad\_*}, \texttt{centered\_\allowbreak dual\_\allowbreak conic\_*}, \texttt{azimuth\_\allowbreak dual\_\allowbreak conic\_*}, \texttt{rolling\_\allowbreak shutter\_\allowbreak banach\_*}, \texttt{factored\_\allowbreak tile\_\allowbreak quad\_*} & $\det(BB^\top)\ge 0$; Rayleigh $S^2$ bound; rank-/$R$-agnostic $M(R)$ with $(R+r)^2$ fit; zero-cancellation pinhole dual conic; exact cold $\phi,\theta$; Banach $r_{\mathrm{RS}}$; convex tile slide\\
\texttt{CatchBounds.Cone/Patch} & 12 & \raggedright\texttt{tile\_\allowbreak keeps\_\allowbreak hit}, \texttt{patch\_\allowbreak keeps\_\allowbreak hit}, \texttt{crossRow}, \texttt{dotRow} & Exact 3D Lagrange cone rejection over affine sampled-ray tile patches (0 lens-smoothness assumptions)\\
\texttt{CatchBounds.Subtile/Cor./Tan.} & 6 & \raggedright\texttt{subtile\_\allowbreak coord}, \texttt{cell}, \texttt{keep\_\allowbreak corner}, \texttt{tangent} & Exact $8\times 8$ quadrant shift ($\pm 8/15$, half-width $7/15$), mirrored corners, and tangent pruning\\
\texttt{CatchBounds.PairOrder/Ticket} & 9 & \raggedright\texttt{order}, \texttt{repair\_\allowbreak rank}, \texttt{tag}, \texttt{parts}, \texttt{endpoints} & 64-bit sort-key injectivity, local tie-repair rank identity, 32-bit work tickets, and stream partitions\\
\texttt{CatchBounds.Motion/Encl.} & 15 & \raggedright\texttt{correlated\_\allowbreak band}, \texttt{scanline}, \texttt{moving\_\allowbreak cross}, \texttt{keep\_\allowbreak hit} & Scanline-coupled rolling-shutter origin/ray enclosure and rim-corrected sensor tile patches\\
\texttt{CatchBounds.Supp./Quad./Draw} & 12 & \raggedright\texttt{support\_\allowbreak keeps\_\allowbreak hit}, \texttt{parent\_\allowbreak and\_\allowbreak quadrant}, \texttt{draw\_\allowbreak preserves\_\allowbreak hit} & Presort tangent pruning, moving quadrant splits, and shared-scanline rolling draw preservation\\
\texttt{CatchBounds.Records/Screen} & 6 & \raggedright\texttt{no\_\allowbreak alias}, \texttt{read\_\allowbreak after\_\allowbreak write}, \texttt{trim\_\allowbreak preserves\_\allowbreak hit} & Non-aliasing 32-lane striped splat record layout and outward-rounded screen interval trimming\\}}{Unified zero-dependency Lean~4.37.1 proof suite (19 modules, 89 theorems, $\sim 4$\,s \texttt{lake build}, zero \texttt{sorry}, verified via \texttt{\#print axioms}). Section~F of the supplement lists every module and the continuous $C^2$ bridge.}

\Spread{Evaluation}{Multi-GPU CUDA benchmarks, exact-ray audit, and stability}\label{sec:eval}
\begin{cols}
We evaluate CATCH in two complementary testbeds: (1) a standalone exact-ray CUDA renderer benchmarked across \textbf{three NVIDIA GPUs} (L40S, A10G, and desktop RTX 5070 Ti) on public scenes at 4K ($3840\times 2160$) and $1280\times 960$, and (2) our matched-pair C++20 reference (\texttt{clang++ -O3 -fno-fast-math}, Apple M5 Max) covering brute-force exact-ray oracle renders, 80 five-scene views (16.76M Gaussians), 274,431 adversarial float32 trials, and 6.17M numerical stability trials.

\minihead{Three-GPU SciArt 4K: UT speed and missed tiles}
We separate two questions: how fast a UT renderer can be, and which tiles it misses. Both UT versions here are our own CUDA code. \emph{Basic UT} is our first version: it counts, scans, and then emits tile pairs, sorts key--value pairs, draws without masks, and keeps its diagnostic counters. \emph{Optimized UT} tests the same seven points but adds the \emph{exact same} $8\times 8$ draw masks, 64-bit sort-key packing, compact pair emission, and two-stream scheduling that CATCH uses, and drops the counters. We let optimized UT pick its fastest measured variant per lens, while CATCH uses a \emph{single fixed configuration} (\texttt{488}) across all four lenses (Table~\ref{tab:gpu}, Fig.~\ref{gpu_3gpu}).

UT accepts all of this work: it becomes \textbf{30.3\%--38.7\%} faster, and its 12 static images do not change by a single RGB8 code. A slow renderer therefore does not explain the missed tiles. CATCH takes $27.6\%$--$40.3\%$ less time than basic UT, but the shared work alone gives UT $94\%$ to $99.7\%$ of that saving on L40S and A10G, and more than all of it on RTX 5070 Ti. Against optimized UT, \textbf{CATCH is faster in all eight} static tests on NVIDIA L40S and A10G. Median frame time is $1.05\%$--$3.94\%$ lower on L40S and $0.13\%$--$1.85\%$ lower on A10G, p95 is lower in all eight, and culling plus emission is $3.4\%$--$11.5\%$ faster. On desktop RTX 5070 Ti, median frame time is $2.85\%$--$4.74\%$ higher. On every GPU, UT still misses the same tiles, and CATCH's times include drawing them. We also built CATCH into a production renderer with a different design. On the same 12 static views, it matched its unpruned reference bit for bit in RGB8 color and 16-bit depth on both L40S and A10G. Crucially, across all 12 SciArt 4K views, CATCH deletes \textbf{68.94M} empty pairs and \textbf{160.16M} empty subtiles—sending \emph{fewer} pairs to sorting than UT ($93.67$M vs.\ $94.18$M)—with \textbf{zero} lost valid ray hits and \textbf{zero} differing RGB8 pixels against the CATCH reference.
\end{cols}
\Wide{gpu_3gpu}{\art{.96}{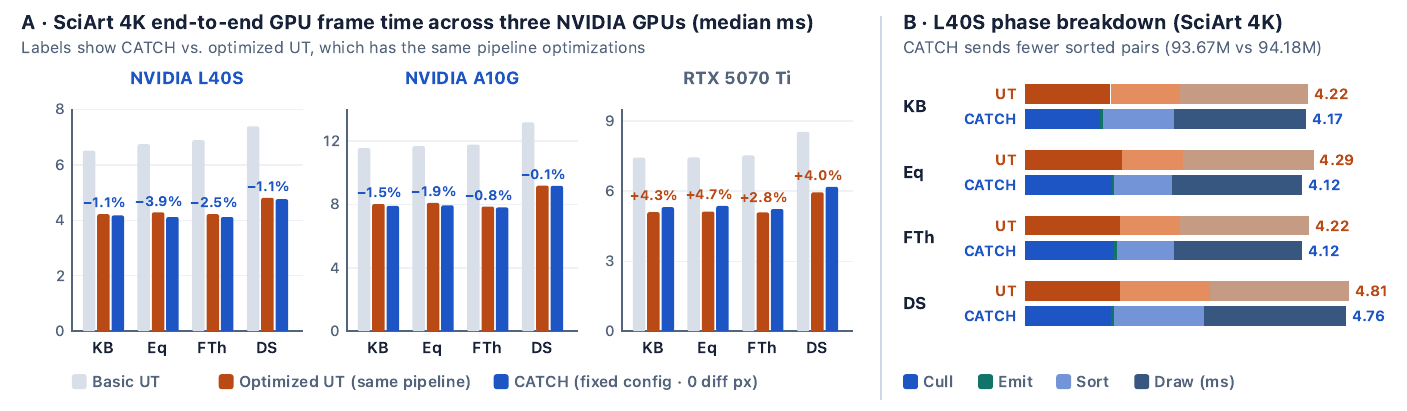}}{SciArt 4K end-to-end GPU frame time across NVIDIA L40S, A10G, and RTX 5070 Ti. A: basic UT (our first version), optimized UT (same seven points, same pipeline as CATCH), and CATCH (fixed config, 0 diff px). Labels above the bars give CATCH's change against optimized UT. B: L40S stage breakdown.}
\Data{tab:gpu}{\footnotesize\tabwide{llrrrrrrr}{GPU & 4K Workload & Basic UT & Opt.\ UT & CATCH & vs.\ Basic & vs.\ Opt. & p95 & Wins\\\midrule
NVIDIA L40S & SciArt KB-$120^\circ$ & 6.513 & 4.218 & \best{4.174} & $-35.9\%$ & \best{$-1.05\%$} & 4.680 & 93/96\\
NVIDIA L40S & SciArt Eq-$180^\circ$ & 6.745 & 4.289 & \best{4.120} & $-38.9\%$ & \best{$-3.94\%$} & 4.638 & 96/96\\
NVIDIA L40S & SciArt F-Theta-$195^\circ$ & 6.891 & 4.222 & \best{4.116} & $-40.3\%$ & \best{$-2.51\%$} & 4.659 & 95/96\\
NVIDIA L40S & SciArt DS-$185^\circ$ & 7.387 & 4.814 & \best{4.762} & $-35.5\%$ & \best{$-1.07\%$} & 5.067 & 91/96\\\midrule
NVIDIA A10G & SciArt KB-$120^\circ$ & 11.554 & 8.030 & \best{7.911} & $-31.5\%$ & \best{$-1.48\%$} & 9.104 & 95/96\\
NVIDIA A10G & SciArt Eq-$180^\circ$ & 11.675 & 8.098 & \best{7.948} & $-31.9\%$ & \best{$-1.85\%$} & 8.880 & 96/96\\
NVIDIA A10G & SciArt F-Theta-$195^\circ$ & 11.785 & 7.871 & \best{7.811} & $-33.7\%$ & \best{$-0.76\%$} & 8.859 & 96/96\\
NVIDIA A10G & SciArt DS-$185^\circ$ & 13.169 & 9.184 & \best{9.172} & $-30.3\%$ & \best{$-0.13\%$} & 9.756 & 86/96\\\midrule
RTX 5070 Ti & SciArt (4 lenses) & 7.43--8.54 & \best{5.09--5.95} & 5.23--6.18 & $-27.6$--$30.5\%$ & $+2.85$--$4.74\%$ & 6.55--7.48 & 76/384\\}}{Standalone exact-ray CUDA full-frame median and p95 times (ms, frame reset through draw, excluding scene load and image readback). Basic UT is our first version and keeps its diagnostic counters. Optimized UT (Opt.) uses the same seven points with the same $8\times 8$ masks, sort keys, and scheduling as CATCH, and chooses its fastest variant per lens; CATCH uses one fixed configuration (\texttt{488}) and maintains zero differing RGB8 pixels vs.\ the unpruned CATCH+CenterSpan reference (UT differs at $25.7$M pixel locations across 12 SciArt views). Per-GPU rows and phase breakdowns appear in Section~B of the supplement.}

\begin{cols}
\minihead{4K rolling-shutter CUDA evaluation (L40S \& A10G)}
On a synthetic 33.33\,ms top-to-bottom rolling-shutter trajectory across all four SciArt 4K lenses (12 moving views, 99.5M pixels; Supplement Section~B, Table~S4), CATCH cuts point projections by \textbf{75.7\%} ($2.20$ vs.\ $9.06$ per eligible splat even against warm-started, early-terminating UT). Extrapolating missing corners on partial rim tiles cuts tile-fit error $1000\times$ and deletes \textbf{3.47M} empty rim pairs; Lean-verified presort tangent pruning (\texttt{CATCH.\allowbreak Sensor.\allowbreak support\_\allowbreak keeps\_\allowbreak hit}) deletes another \textbf{3.03M} pairs; and pairing two pixels on the same scanline to share one rolling-shutter camera transform (\texttt{CATCH.\allowbreak Sensor.\allowbreak draw\_\allowbreak preserves\_\allowbreak hit}) plus longest-list-first tile scheduling cuts draw time by \textbf{10.2\%} on L40S and \textbf{12.3\%} on A10G (winning 288/288 paired runs with zero register spills). Giving UT the exact same shared-row draw, 32-bit local-rank sort, and scheduling optimizations, CATCH renders 4K rolling shutter in \textbf{4.17--4.91\,ms} on L40S. Its complete coverage adds at most $9.2\%$ to median frame time over optimized UT across the eight GPU--lens pairs (Supplement Table~S4), while matching the swept reference with \textbf{0 missed pairs and 0 differing pixels}—whereas UT omits \textbf{2,139,459} splat--tile pairs with at least one valid hit (\textbf{1,007,773} reaching blending for \textbf{142.5M} accepted samples, \textbf{25,779,523} differing RGB8 pixels).

\minihead{Six-scene 42-workload L40S sweep and exact-ray audit}
Across 42 single-camera L40S workloads spanning six public scenes (\emph{Bicycle}, \emph{Garden}, \emph{Mill 19}, \emph{SciArt}, \emph{Train}, \emph{Truck}) at $1280\times 960$ and 4K (Section~C of the supplement), and \emph{before} affine ray-patch pruning, CATCH+CenterSpan beats basic UT on GPU culling in \textbf{42/42} workloads and beats CATCH without CenterSpan in \textbf{42/42} workloads (\textbf{126/126} pose medians, $-4.73\%$ median, up to $-8.38\%$ / $-2.13$\,ms, zero differing RGB8 pixels). Section~C also lists the total frame times of this earlier version. Against 32 independent off-axis $64\times 64$ GPU ray-reference patches, UT differs on \textbf{35,775} pixels while CATCH and CATCH+CenterSpan differ on \textbf{5} pixels total—every one by a single RGB8 code ($99.986\%$ fewer differing pixels, currently under single-pixel trace for depth-tie rounding).

In our full-image CPU brute-force exact 3D-ray oracle audit ($384\times 384$, deterministic subsets of \emph{Truck} and \emph{Garden} keeping 100\% of hard splats $\alpha > 0.015$; Table~\ref{tab:oracle}, Fig.~\ref{xray_plate}), \emph{all five UT-based baselines produce identical error maps} (2,217--2,456 missed pairs, $37.42$--$43.77$\,dB), while CATCH records \textbf{0 missed tiles} and \textbf{PSNR $= \infty$}. Across 80 five-scene C++20 views (16.76M Gaussians, $1280\times 960$, Supplement Section~D), up to \textbf{98.5\%} of splats (\textbf{95.0\%} mean) take the 1-load fast path, cutting mean C++20 cull time by \textbf{31.0\%} ($204.37 \to 141.01$\,ms/view, retaining 98.5\% of fast-path savings; up to $1.95\times$ per-scene speedup).

\minihead{Adversarial soundness and float32 stability}
Across 274,431 adversarial ellipsoids spanning seven camera models (180,984 radial + 43,447 Brown--Conrady + 50,000 rolling shutter, separate from the rendered views), 3DGUT-style UT misses \textbf{177,308 / 180,984} radial tests, unpadded Jacobians miss 86,098 / 180,984, and heuristic $1.5$ misses 1,990 / 180,984, whereas \textbf{CATCH records 0 / 274,431 misses} (Fig.~\ref{stability}B). Across 64,000 pinhole sweep trials ($f \in [500, 7500]$\,px), centered dual conics cut max error from \textbf{178\%} (11 crashes) to \textbf{$4.47\times 10^{-7}$} (0 failures, Fig.~\ref{stability}A), and across 6,166,477 real Gaussians, Cauchy--Binet and factored tile slides eliminate all 122,703 determinant and 7,006 tile-quadratic errors.
\end{cols}
\ifanon
\Wide{xray_plate}{\art{.98}{catch_plate_1row}}{Exact-ray oracle decision and recovery plate on Truck Equidistant $180^\circ$ ($384\times 384$, 245,813 splats). Left to right: brute-force exact-ray reference, 7-point UT $20\times$ error (2,443 missed pairs, 37.42\,dB), CATCH $20\times$ error (zero differing pixels, $\mathrm{PSNR}=\infty$), and categorical routing and recovery map (cobalt: fast 1-load LUT dominant; teal: cold envelope; terracotta: 408/576 UT-missed tiles recovered by CATCH; 83.7\% fast-path splats). The identical dropout mechanism scales to 2,139,459 UT-missed pairs (25.78M differing pixels) in our 4K rolling-shutter CUDA evaluation (Supplement Section~B, Table~S4).}
\else
\Wide{xray_plate}{\art{.98}{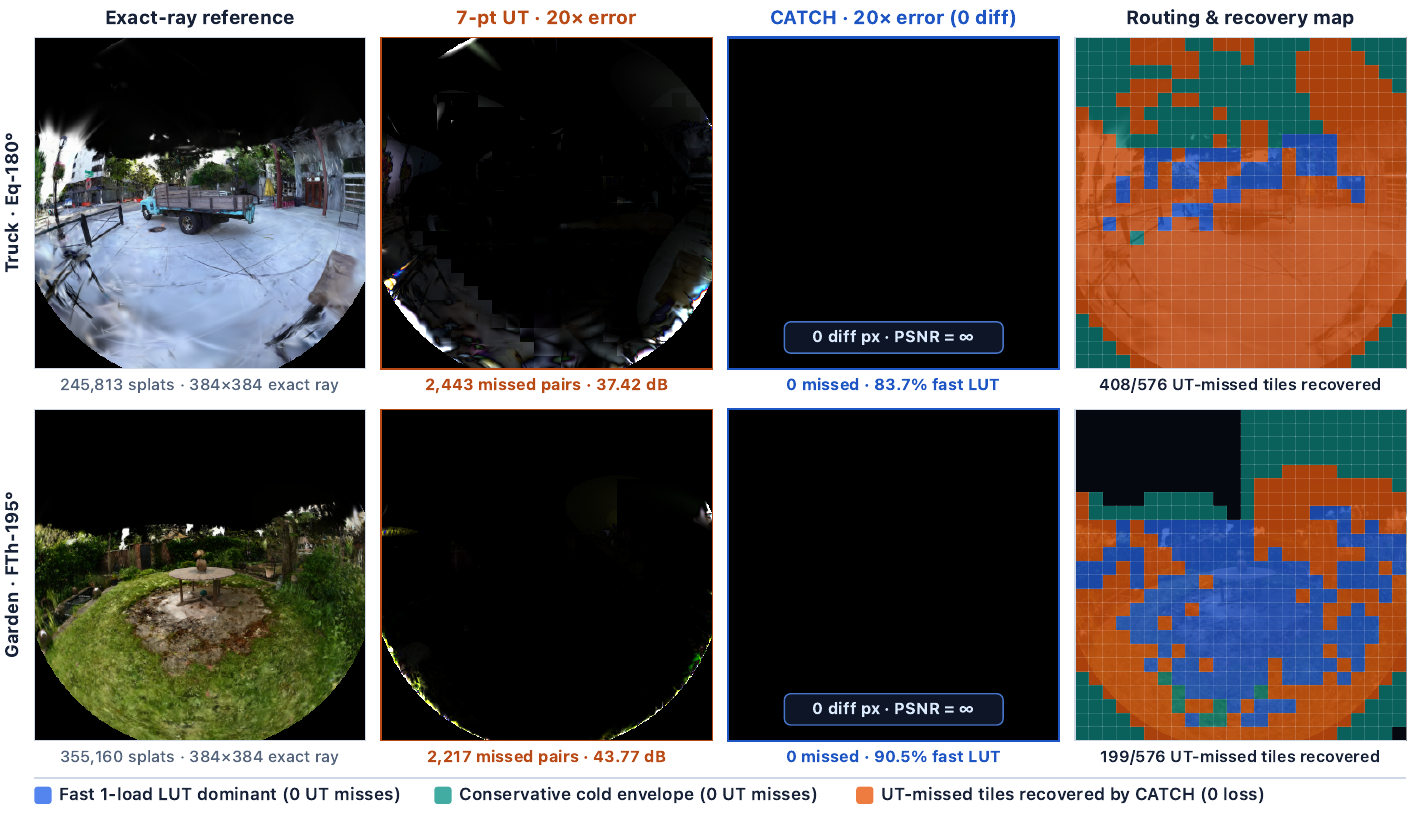}}{Exact-ray oracle decision and recovery plates ($384\times 384$, deterministic subsets; top: Truck Equidistant $180^\circ$, bottom: Garden F-Theta $195^\circ$). Left to right: brute-force exact-ray reference, 7-point UT $20\times$ error, CATCH $20\times$ error (zero differing pixels, $\mathrm{PSNR}=\infty$), and categorical tile routing and recovery map (cobalt: fast 1-load LUT dominant; teal: conservative cold envelope; terracotta: UT-missed tiles recovered by CATCH—408/576 on Truck, 199/576 on Garden; 83.7\% and 90.5\% fast-path splats). The identical dropout mechanism scales to 2,139,459 UT-missed pairs (25.78M differing pixels) in our 4K rolling-shutter CUDA evaluation (Supplement Section~B, Table~S4).}
\fi
\Data{tab:oracle}{\footnotesize\tabwide{llrrrrrr}{View / Lens (subset) & Cull mode & Pairs & Pair $\Delta$ & Missed & Valid-$c$ & Max $\Delta$ & PSNR\\\midrule
Truck / Eq-$180^\circ$ (245.8K) & 5 UT baselines (identical) & 393,066 & baseline & 2,443 & 1,379 & 0.448 & 37.42\,dB\\
 & \best{CATCH (Ours)} & 460,305 & +17.1\% & \best{0} & \best{0} & \best{0.000} & \best{$\infty$}\\\midrule
Truck / FTh-$195^\circ$ (245.3K) & 5 UT baselines (identical) & 393,300 & baseline & 2,456 & 1,309 & 0.399 & 38.80\,dB\\
 & \best{CATCH (Ours)} & 459,457 & +16.8\% & \best{0} & \best{0} & \best{0.000} & \best{$\infty$}\\\midrule
Garden / FTh-$195^\circ$ (355.2K) & 5 UT baselines (identical) & 504,341 & baseline & 2,217 & 172 & 0.491 & 43.77\,dB\\
 & \best{CATCH (Ours)} & 533,799 & +5.8\% & \best{0} & \best{0} & \best{0.000} & \best{$\infty$}\\}}{Brute-force exact 3D-ray oracle audit ($384\times 384$, deterministic stride keeping 100\% of splats with $\alpha > 0.015$). All five UT baselines produce identical errors; only CATCH removes every missed tile.}
\ifanon\else\Wide{benchmarks}{\art{.96}{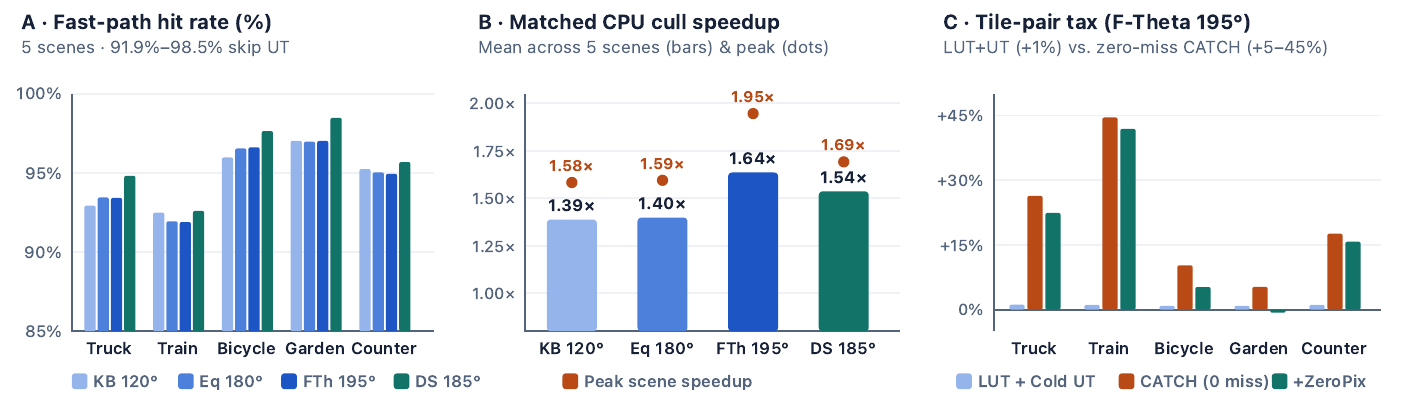}}{Five-scene C++20 radial benchmarks ($1280\times 960$, 80 views, 16.76M Gaussians) prior to affine ray-patch pruning: fast-path hit rate (up to $98.5\%$, $95.0\%$ avg), per-scene cull speedup (up to $1.95\times$), and baseline box tile-pair overhead ($+5.3\%$ to $+59.3\%$ across all four lenses; eliminated at 4K by \S\ref{sec:tight}).}\fi
\Wide{stability}{\art{.96}{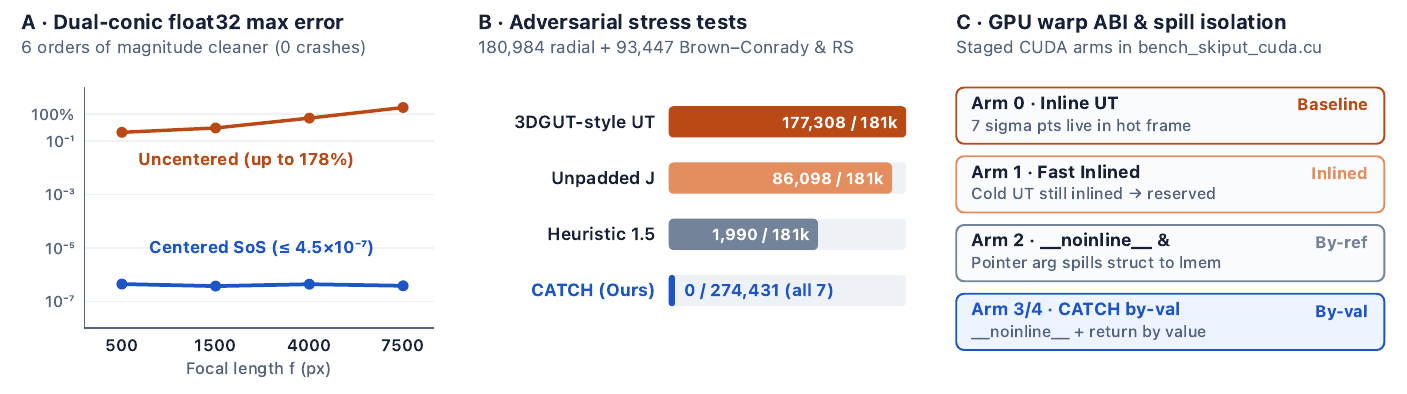}}{Left: centered sum-of-squares dual conic keeps max float32 error below $4.5\times 10^{-7}$ across $f \in [500, 7500]$\,px vs.\ $178\%$ error and 11 crashes in uncentered dual quadrics. Center: 0 / 274,431 adversarial misses across all seven camera models (180,984 radial + 93,447 Brown--Conrady and rolling shutter). Right: four-arm GPU ABI design isolating register reservation and caller-frame spills.}

\ifanon\section{Limitations and conclusion}\else\Spread{Limits and conclusion}{Limitations and conclusion}\fi
\begin{cols}
\minihead{Limitations}
First, when the camera origin lies strictly inside $\mathcal{E}_k$ or an ellipsoid spans $\ge 180^\circ$, \texttt{ColdEllipsoid\allowbreak Sector} falls back conservatively to the full lens circle ($<0.05\%$ of splats), and non-monotonic distortion polynomials clip at the calibrated domain boundary. Second, extreme close-up rolling-shutter motion ($\kappa_{\mathrm{RS}} \ge \kappa_{\max}$) requires a cold swept time box. Third, our 89 Lean~4 theorems establish exact algebraic, rational, and integer-word properties; continuous $C^2$ integration, host LUT sampling ($64\times 1.005$), and float32 rounding remain empirically verified—and five 1-LSB off-axis differences across 32 static GPU patches remain under trace for depth-tie ordering. Fourth, frame time against optimized UT depends on GPU and shutter: optimized UT retains a $2.85\%$--$4.74\%$ edge on static RTX 5070 Ti and $2.14\%$--$9.16\%$ on 7/8 rolling-shutter GPU--lens pairs while dropping 2.14M contributing pairs; these sweeps currently cover 4K SciArt only. Fifth, both UT versions are our own CUDA implementations, and the speed results come from our research renderer. In the production renderer, the existing culling method is still faster than CATCH.

\minihead{Conclusion}
Physical AI simulation—autonomous driving, aerial autonomy, and embodied robotics—depends on rendering massive 3D reconstructions through wide-angle fisheye, highway telephoto, and rolling-shutter sensors without injecting false-negative blind spots into perception feeds. Because exact 3D-ray shading does not depend on the 2D footprint, tile culling can use conservative bounds. By uniting a three-tier analytic projection hierarchy with 4K tight coverage (CenterSpan, rim-corrected affine ray-patch cones, $8\times 8$ subtiles, scanline-coupled rolling motion, shared-row transforms, and dual-stream tickets), \textbf{CATCH} matches its reference pixel for pixel in all 24 static and rolling-shutter SciArt 4K views. CATCH can therefore be both more correct and faster than a highly optimized UT: in our research renderer, it beats the fastest UT variant we built in all eight static 4K tests on L40S and A10G. On RTX 5070 Ti and under rolling shutter it adds at most $9.2\%$, while that UT changes $25.78$M rolling-shutter pixels. Its algebraic steps are machine-checked in 89 Lean~4 theorems.

\minihead{Use of generative tools}
The algorithms, mathematical formulations, and core rendering implementations were designed and authored directly by the author. AI tools (OpenAI Codex and Google Gemini) assisted with Lean 4 formal verification, automated test execution and benchmark orchestration at scale, vector SVG diagram generation, and editorial layout. All empirical benchmarks, rendered oracle images, spatial X-ray maps, and Lean 4 builds were executed directly from saved code and public scene reconstructions, and the author takes full responsibility for the manuscript, proofs, and results.

\end{cols}

\ifhtmlmode
\newcommand{\doi}[1]{\href{https://doi.org/#1}{\nolinkurl{doi:#1}}}
\newcommand{\showeprint}[2][]{\href{https://arxiv.org/abs/#2}{arXiv:#2}}
\newcommand{\showURL}[1]{#1}
\bibliographystyle{ACM-Reference-Format}\bibliography{references}
\else
\room{.26\textheight}\addvspace{20pt}\markboth{References}{}\pdfbookmark[1]{References}{bib}
\begingroup\small\setlength{\bibsep}{2.4pt}
\newcommand{\doi}[1]{\href{https://doi.org/#1}{\nolinkurl{doi:#1}}}
\newcommand{\showeprint}[2][]{\href{https://arxiv.org/abs/#2}{arXiv:#2}}
\newcommand{\showURL}[1]{#1}
\bibliographystyle{ACM-Reference-Format}\bibliography{references}

%%% -*-BibTeX-*-
%%% Do NOT edit. File created by BibTeX with style
%%% ACM-Reference-Format-Journals [18-Jan-2012].

\begin{thebibliography}{17}

%%% ====================================================================
%%% NOTE TO THE USER: you can override these defaults by providing
%%% customized versions of any of these macros before the \bibliography
%%% command.  Each of them MUST provide its own final punctuation,
%%% except for \shownote{} and \showURL{}.  The latter does
%%% not use final punctuation, in order to avoid confusing it with
%%% the Web address.
%%%
%%% To suppress output of a particular field, define its macro to expand
%%% to an empty string, or better, \unskip, like this:
%%%
%%% \newcommand{\showURL}[1]{\unskip}   % LaTeX syntax
%%%
%%% \def \showURL #1{\unskip}           % plain TeX syntax
%%%
%%% ====================================================================

\ifx \showCODEN    \undefined \def \showCODEN     #1{\unskip}     \fi
\ifx \showISBNx    \undefined \def \showISBNx     #1{\unskip}     \fi
\ifx \showISBNxiii \undefined \def \showISBNxiii  #1{\unskip}     \fi
\ifx \showISSN     \undefined \def \showISSN      #1{\unskip}     \fi
\ifx \showLCCN     \undefined \def \showLCCN      #1{\unskip}     \fi
\ifx \shownote     \undefined \def \shownote      #1{#1}          \fi
\ifx \showarticletitle \undefined \def \showarticletitle #1{#1}   \fi
\ifx \showURL      \undefined \def \showURL       {\relax}        \fi
% The following commands are used for tagged output and should be
% invisible to TeX
\providecommand\bibfield[2]{#2}
\providecommand\bibinfo[2]{#2}
\providecommand\natexlab[1]{#1}
\providecommand\showeprint[2][]{arXiv:#2}
\makeatletter
\@ifundefined{NAT@parse@date}{}{\let\NAT@parse@date@orig\NAT@parse@date}
\@ifundefined{NAT@parse@date}{}{\def\NAT@parse@date#1#2#3#4#5#6@@{\NAT@parse@date@orig#1#2#3#4#5#6@@\def\NAT@tempyear{0000}\def\NAT@tempexlab{{?}}\ifx\NAT@year\NAT@tempyear\ifx\NAT@exlab\NAT@tempexlab\def\NAT@date{[n.\,d.]}\else\edef\NAT@date{[n.\,d.]\NAT@exlab}\fi\fi}}
\makeatother

\bibitem[de~Moura and Ullrich(2021)]%
        {demoura2021lean4}
\bibfield{author}{\bibinfo{person}{Leonardo de Moura} {and}
  \bibinfo{person}{Sebastian Ullrich}.} \bibinfo{year}{2021}\natexlab{}.
\newblock \showarticletitle{The {Lean~4} Theorem Prover and Programming
  Language}. In \bibinfo{booktitle}{\emph{International Conference on Automated
  Deduction (CADE)}}. \bibinfo{pages}{625--635}.
\newblock
\href{https://doi.org/10.1007/978-3-030-79876-5_37}{doi:\nolinkurl{10.1007/978-3-030-79876-5_37}}


\bibitem[Huang et~al\mbox{.}(2024b)]%
        {huang20242dgs}
\bibfield{author}{\bibinfo{person}{Binbin Huang}, \bibinfo{person}{Zehao Yu},
  \bibinfo{person}{Anpei Chen}, \bibinfo{person}{Andreas Geiger}, {and}
  \bibinfo{person}{Shenghua Gao}.} \bibinfo{year}{2024}\natexlab{b}.
\newblock \showarticletitle{{2D} Gaussian Splatting for Geometrically Accurate
  Radiance Fields}. In \bibinfo{booktitle}{\emph{ACM SIGGRAPH Conference
  Proceedings}}.
\newblock
\href{https://doi.org/10.1145/3641519.3657428}{doi:\nolinkurl{10.1145/3641519.3657428}}


\bibitem[Huang et~al\mbox{.}(2024a)]%
        {huang2024optimal}
\bibfield{author}{\bibinfo{person}{Letian Huang}, \bibinfo{person}{Jiayang
  Bai}, \bibinfo{person}{Jie Guo}, \bibinfo{person}{Yuanqi Li}, {and}
  \bibinfo{person}{Yanwen Guo}.} \bibinfo{year}{2024}\natexlab{a}.
\newblock \showarticletitle{On the Error Analysis of {3D} Gaussian Splatting
  and an Optimal Projection Strategy}. In \bibinfo{booktitle}{\emph{Proceedings
  of the European Conference on Computer Vision (ECCV)}}.
\newblock
\showeprint{2402.00752}


\bibitem[Kannala and Brandt(2006)]%
        {kannala2006generic}
\bibfield{author}{\bibinfo{person}{Juho Kannala} {and} \bibinfo{person}{Sami~S.
  Brandt}.} \bibinfo{year}{2006}\natexlab{}.
\newblock \showarticletitle{A Generic Camera Model and Calibration Method for
  Conventional, Wide-Angle, and Fish-Eye Lenses}.
\newblock \bibinfo{journal}{\emph{IEEE Transactions on Pattern Analysis and
  Machine Intelligence (TPAMI)}} \bibinfo{volume}{28}, \bibinfo{number}{8}
  (\bibinfo{year}{2006}), \bibinfo{pages}{1335--1340}.
\newblock
\href{https://doi.org/10.1109/TPAMI.2006.153}{doi:\nolinkurl{10.1109/TPAMI.2006.153}}


\bibitem[Kerbl et~al\mbox{.}(2023)]%
        {kerbl20233dgs}
\bibfield{author}{\bibinfo{person}{Bernhard Kerbl}, \bibinfo{person}{Georgios
  Kopanas}, \bibinfo{person}{Thomas Leimk{\"u}hler}, {and}
  \bibinfo{person}{George Drettakis}.} \bibinfo{year}{2023}\natexlab{}.
\newblock \showarticletitle{3D Gaussian Splatting for Real-Time Radiance Field
  Rendering}.
\newblock \bibinfo{journal}{\emph{ACM Transactions on Graphics (SIGGRAPH)}}
  \bibinfo{volume}{42}, \bibinfo{number}{4} (\bibinfo{year}{2023}),
  \bibinfo{pages}{139:1--139:14}.
\newblock
\href{https://doi.org/10.1145/3592433}{doi:\nolinkurl{10.1145/3592433}}


\bibitem[Kurzhanski and V{\'a}lyi(1997)]%
        {kurzhanski1997ellipsoidal}
\bibfield{author}{\bibinfo{person}{Alexander Kurzhanski} {and}
  \bibinfo{person}{Istv{\'a}n V{\'a}lyi}.} \bibinfo{year}{1997}\natexlab{}.
\newblock \bibinfo{booktitle}{\emph{Ellipsoidal Calculus for Estimation and
  Control}}.
\newblock \bibinfo{publisher}{Birkh{\"a}user Boston}.
\newblock
\href{https://doi.org/10.1007/978-1-4612-0277-6}{doi:\nolinkurl{10.1007/978-1-4612-0277-6}}


\bibitem[Liao et~al\mbox{.}(2024)]%
        {liao2024fisheyegs}
\bibfield{author}{\bibinfo{person}{Zimu Liao}, \bibinfo{person}{Siyan Chen},
  \bibinfo{person}{Rong Fu}, \bibinfo{person}{Yi Wang},
  \bibinfo{person}{Zhongling Su}, \bibinfo{person}{Hao Luo},
  \bibinfo{person}{Li Ma}, \bibinfo{person}{Linning Xu}, \bibinfo{person}{Bo
  Dai}, \bibinfo{person}{Hengjie Li}, {et~al\mbox{.}}}
  \bibinfo{year}{2024}\natexlab{}.
\newblock \showarticletitle{Fisheye-{GS}: Lightweight and Extensible Gaussian
  Splatting Module for Fisheye Cameras}. In \bibinfo{booktitle}{\emph{ECCV
  Workshop on Neural Fields Beyond Conventional Cameras}}.
\newblock
\showeprint{2409.04751}


\bibitem[Moenne-Loccoz et~al\mbox{.}(2024)]%
        {moenneloccoz20243dgrt}
\bibfield{author}{\bibinfo{person}{Nicolas Moenne-Loccoz},
  \bibinfo{person}{Ashkan Mirzaei}, \bibinfo{person}{Or Perel},
  \bibinfo{person}{Riccardo de Lutio}, \bibinfo{person}{Janick
  Martinez~Esturo}, \bibinfo{person}{Gavriel State}, \bibinfo{person}{Sanja
  Fidler}, \bibinfo{person}{Nicholas Sharp}, {and} \bibinfo{person}{{\v{Z}}an
  Goj{\v{c}}i{\v{c}}}.} \bibinfo{year}{2024}\natexlab{}.
\newblock \showarticletitle{{3D} Gaussian Ray Tracing: Fast Tracing of Particle
  Scenes}.
\newblock \bibinfo{journal}{\emph{ACM Transactions on Graphics (SIGGRAPH
  Asia)}} \bibinfo{volume}{43}, \bibinfo{number}{6} (\bibinfo{year}{2024}).
\newblock
\href{https://doi.org/10.1145/3687934}{doi:\nolinkurl{10.1145/3687934}}


\bibitem[Radl et~al\mbox{.}(2024)]%
        {radl2024stopthepop}
\bibfield{author}{\bibinfo{person}{Lukas Radl}, \bibinfo{person}{Michael
  Steiner}, \bibinfo{person}{Mathias Parger}, \bibinfo{person}{Alexander
  Weinrauch}, \bibinfo{person}{Bernhard Kerbl}, {and} \bibinfo{person}{Markus
  Steinberger}.} \bibinfo{year}{2024}\natexlab{}.
\newblock \showarticletitle{{StopThePop}: Sorted Gaussian Splatting for
  View-Consistent Real-Time Rendering}.
\newblock \bibinfo{journal}{\emph{ACM Transactions on Graphics (SIGGRAPH)}}
  \bibinfo{volume}{43}, \bibinfo{number}{4} (\bibinfo{year}{2024}).
\newblock
\href{https://doi.org/10.1145/3658187}{doi:\nolinkurl{10.1145/3658187}}


\bibitem[Sigg et~al\mbox{.}(2006)]%
        {sigg2006quadrics}
\bibfield{author}{\bibinfo{person}{Christian Sigg}, \bibinfo{person}{Tim
  Weyrich}, \bibinfo{person}{Mario Botsch}, {and} \bibinfo{person}{Markus
  Gross}.} \bibinfo{year}{2006}\natexlab{}.
\newblock \showarticletitle{{GPU}-Based Ray-Casting of Quadratic Surfaces}. In
  \bibinfo{booktitle}{\emph{Proceedings of the Eurographics Symposium on
  Point-Based Graphics (PBG)}}. \bibinfo{pages}{59--65}.
\newblock
\href{https://doi.org/10.2312/SPBG/SPBG06/059-065}{doi:\nolinkurl{10.2312/SPBG/SPBG06/059-065}}


\bibitem[Tu et~al\mbox{.}(2026)]%
        {gofish2026}
\bibfield{author}{\bibinfo{person}{Allen Tu}, \bibinfo{person}{Meher~Gitika
  Karumuri}, \bibinfo{person}{Shifan Zhu}, \bibinfo{person}{Hailing Wang},
  \bibinfo{person}{Yen-Liang Lin}, \bibinfo{person}{David Held},
  \bibinfo{person}{Matthias Zwicker}, {and} \bibinfo{person}{Tom Goldstein}.}
  \bibinfo{year}{2026}\natexlab{}.
\newblock \showarticletitle{{GOFish}: Full Field-of-View Gaussian Splatting and
  Mesh Extraction}.
\newblock \bibinfo{journal}{\emph{arXiv preprint arXiv:2610.37818}}
  (\bibinfo{year}{2026}).
\newblock
\showeprint{2610.37818}


\bibitem[Usenko et~al\mbox{.}(2018)]%
        {usenko2018doublesphere}
\bibfield{author}{\bibinfo{person}{Vladyslav Usenko}, \bibinfo{person}{Nikolaus
  Demmel}, {and} \bibinfo{person}{Daniel Cremers}.}
  \bibinfo{year}{2018}\natexlab{}.
\newblock \showarticletitle{The Double Sphere Camera Model}. In
  \bibinfo{booktitle}{\emph{International Conference on 3D Vision (3DV)}}.
  \bibinfo{pages}{552--560}.
\newblock
\href{https://doi.org/10.1109/3DV.2018.00069}{doi:\nolinkurl{10.1109/3DV.2018.00069}}


\bibitem[Wan and van~der Merwe(2000)]%
        {wan2000ukf}
\bibfield{author}{\bibinfo{person}{Eric~A. Wan} {and} \bibinfo{person}{Rudolph
  van~der Merwe}.} \bibinfo{year}{2000}\natexlab{}.
\newblock \showarticletitle{The Unscented {Kalman} Filter for Nonlinear
  Estimation}. In \bibinfo{booktitle}{\emph{IEEE Adaptive Systems for Signal
  Processing, Communications, and Control Symposium}}.
  \bibinfo{pages}{153--158}.
\newblock
\href{https://doi.org/10.1109/ASSPCC.2000.882463}{doi:\nolinkurl{10.1109/ASSPCC.2000.882463}}


\bibitem[Wu et~al\mbox{.}(2025)]%
        {wu20253dgut}
\bibfield{author}{\bibinfo{person}{Qi Wu}, \bibinfo{person}{Janick
  Martinez~Esturo}, \bibinfo{person}{Ashkan Mirzaei}, \bibinfo{person}{Nicolas
  Moenne-Loccoz}, {and} \bibinfo{person}{{\v{Z}}an Goj{\v{c}}i{\v{c}}}.}
  \bibinfo{year}{2025}\natexlab{}.
\newblock \showarticletitle{{3DGUT}: Enabling Distorted Cameras and Secondary
  Rays in Gaussian Splatting}. In \bibinfo{booktitle}{\emph{Proceedings of the
  IEEE/CVF Conference on Computer Vision and Pattern Recognition (CVPR)}}.
\newblock
\showeprint{2412.12507}


\bibitem[Ye et~al\mbox{.}(2025)]%
        {ye2025gsplat}
\bibfield{author}{\bibinfo{person}{Vickie Ye}, \bibinfo{person}{Ruilong Li},
  \bibinfo{person}{Justin Kerr}, \bibinfo{person}{Matias Turkulainen},
  \bibinfo{person}{Brent Yi}, \bibinfo{person}{Zhuoyang Pan},
  \bibinfo{person}{Otto Seiskari}, \bibinfo{person}{Jianbo Ye},
  \bibinfo{person}{Jeffrey Hu}, \bibinfo{person}{Matthew Tancik}, {and}
  \bibinfo{person}{Angjoo Kanazawa}.} \bibinfo{year}{2025}\natexlab{}.
\newblock \showarticletitle{gsplat: An Open-Source Library for Gaussian
  Splatting}.
\newblock \bibinfo{journal}{\emph{Journal of Machine Learning Research (JMLR)}}
   \bibinfo{volume}{26} (\bibinfo{year}{2025}).
\newblock
\showeprint{2409.06765}


\bibitem[Yu et~al\mbox{.}(2024)]%
        {yu2024mipsplatting}
\bibfield{author}{\bibinfo{person}{Zehao Yu}, \bibinfo{person}{Anpei Chen},
  \bibinfo{person}{Binbin Huang}, \bibinfo{person}{Torsten Sattler}, {and}
  \bibinfo{person}{Andreas Geiger}.} \bibinfo{year}{2024}\natexlab{}.
\newblock \showarticletitle{Mip-Splatting: Alias-Free {3D} Gaussian Splatting}.
  In \bibinfo{booktitle}{\emph{Proceedings of the IEEE/CVF Conference on
  Computer Vision and Pattern Recognition (CVPR)}}.
\newblock
\href{https://doi.org/10.1109/CVPR52733.2024.01839}{doi:\nolinkurl{10.1109/CVPR52733.2024.01839}}


\bibitem[Zwicker et~al\mbox{.}(2001)]%
        {zwicker2001ewa}
\bibfield{author}{\bibinfo{person}{Matthias Zwicker},
  \bibinfo{person}{Hanspeter Pfister}, \bibinfo{person}{Jeroen van Baar}, {and}
  \bibinfo{person}{Markus Gross}.} \bibinfo{year}{2001}\natexlab{}.
\newblock \showarticletitle{{EWA} Volume Splatting}. In
  \bibinfo{booktitle}{\emph{Proceedings of IEEE Visualization}}.
  \bibinfo{pages}{29--36}.
\newblock
\href{https://doi.org/10.1109/VISUAL.2001.964490}{doi:\nolinkurl{10.1109/VISUAL.2001.964490}}


\end{thebibliography}
\endgroup
\fi
\end{document}